\pdfoutput=1
\documentclass[PAPER, atlasdraft=false, cernpreprint, UKenglish, texmf, orcidlogo]{atlasdoc}
\usepackage[subcaption=true]{atlaspackage}
\usepackage{comment}
\usepackage{atlasbiblatex}

\usepackage[BSM,snippets]{atlasphysics}
\usepackage{collcell,multirow,threeparttable}
\graphicspath{{logos/}{figures/}{figures/introduction/}{figures/calibration/}{figures/background/}{figures/results/}{figures/aux/}}

\usepackage{ANA-EXOT-2024-25-PAPER-defs}

\AtlasTitle{Search for long-lived charged particles based on ATLAS muon spectrometer time-of-flight information from 13~TeV \(pp\) collisions}

\AtlasAbstract{%
A search for charged long-lived massive particles is presented, performed on the full \(140~\mathrm{fb}^{-1}\) dataset from \(\sqrt{s}=13\)~TeV proton--proton collisions recorded by the ATLAS detector at the CERN LHC between 2015 and 2018. It is based on the mass of candidates reconstructed from measurements of time-of-flight observables in the resistive-plate chambers of the muon spectrometer, sensitive to the relatively low velocity of heavy charged particles. No significant deviations from the expected Standard Model background are observed and constraints are set on several supersymmetric scenarios. Pair production of detector-stable \(\tilde{\tau}_{1}\) and \(\tilde{\tau}_{2}\) particles is excluded for masses below 615~GeV and 725~GeV, respectively, while production of meta-stable chirally pure \(\tilde{\tau}_\mathrm{L+R}\) pairs is excluded for \(\tilde{\tau}_\mathrm{L+R}\) masses below 790~GeV. Pair production of detector-stable charginos \(\tilde{\chi}_{1}^{\pm}\) is excluded for masses below 1230~GeV, while pair production of gluinos \(\tilde{g}\) that form \(R\)-hadrons is excluded for masses below 2.1~TeV. The sensitivity to \(\tilde{\tau}\)-sleptons is significantly better than in previous searches for \(\tilde{\tau}_{1}\) and \(\tilde{\tau}_\mathrm{L+R}\), whereas an interpretation for \(\tilde{\tau}_{2}\) production is presented for the first time. }

\AtlasRefCode{EXOT-2024-25}

\PreprintIdNumber{CERN-EP-2026-269}

\AtlasDate{\today}

\AtlasJournal{JHEP}
\hypersetup{pdftitle={ATLAS document},pdfauthor={The ATLAS Collaboration}}

\begin{document}

\maketitle

\tableofcontents

%
\section{Introduction}

One of the main purposes of the experiments at the CERN Large Hadron Collider (LHC)~\cite{Evans:2008zzb} is to search for physics beyond the Standard Model (BSM physics). With no evidence of such phenomena seen so far, stringent bounds have been set on BSM models. These searches typically focus on particles with decay lengths of \(c\tau < 1\)~mm in the laboratory frame, thus potentially missing delayed particle decays or metastable particles. Such long-lived particles (LLPs) are predicted in a variety of theories that extend the Standard Model (SM)~\cite{Fairbairn:2006gg}. Several supersymmetric (SUSY) models~\cite{Golfand:1971iw, Volkov:1973ix, Wess:1974tw, Wess:1974jb, Ferrara:1974pu, Salam:1974ig}, which either conserve~\cite{Farrar:1978xj, Fairbairn:2006gg, Kolda:1997wt, Baer:1998pg, Gates:1999ei, Giudice:2004tc, Arkani-Hamed:2004zhs} or
violate~\cite{Dreiner:1997uz, Berger:2003kc, Barbier:2004ez} \(R\)-parity, feature long-lived charged sleptons (\slepton), squarks (\squark), gluinos (\gluino) and charginos (\chinopm) in their particle spectrum.

The production of LLPs in colliders may be manifested through a broad range of signatures~\cite{Lee:2018pag,Alimena:2019zri}.  They can be neutral and decay into SM particles visible in the detector, giving rise to objects with large impact parameters and displaced vertices with respect to the collision vertex. Conversely, if they are charged and decay into neutral or other invisible particles, they can be characterised by a disappearing track. Moreover, if they are massive, charged and detector-stable, i.e.\ leave the detector volume without decaying, they can be observed as highly ionising particles, via their large ionisation energy loss (\dedx), and/or as travelling significantly slower than the speed of light, via time-of-flight  (\tof) measurements.

\begin{figure}[htp]
\centering
\subfloat[\label{fig:staustau}]{
\includegraphics[width=0.27\textwidth]{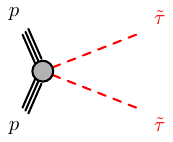}
}
\hfill
\subfloat[\label{fig:c1c1}]{
\includegraphics[width=0.27\textwidth]{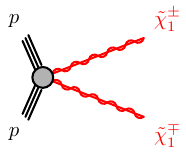}
}
\hfill
\subfloat[\label{fig:gogo}]{
\includegraphics[width=0.27\textwidth]{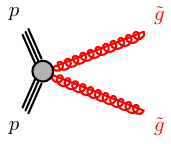}
}
\caption{Feynman diagrams for pair production of stable \protect\subref{fig:staustau} \(\stau\)-sleptons, \protect\subref{fig:c1c1} charginos, and \protect\subref{fig:gogo} gluinos in \pp collisions.}
\end{figure}

This search focuses on meta-stable massive particles (SMPs) carrying a single unit of electric charge. SMPs have electroweak interactions, can have residual strong interactions, reach the muon spectrometer (MS) and can be reconstructed as \enquote{combined} tracks (based on MS and inner-detector measurements) in the same way as muons, yet their high mass makes them slow-moving. The analysis relies on precise timing measurements in the muon spectrometer, leveraging the \(\sim\)nanosecond time resolution of resistive-plate chambers in a comprehensive approach involving several signal regions to cover different reconstruction scenarios.  The background comes mainly from muons with mismeasured velocity, and it is estimated in a fully data-driven way.
The result is based on the full LHC Run~2 dataset of \(\lumi\) of proton--proton (\pp) collisions at a centre-of-mass energy of \(13\)~\tev recorded by ATLAS during 2015--2018.
Searches for long-lived \stau-sleptons are motivated by gauge-mediated SUSY breaking (GMSB)~\cite{Dine:1981gu, AlvarezGaume:1981wy, Nappi:1982hm, Dine:1993yw, Dine:1994vc, Dine:1995ag, Kolda:1997wt, Felea:2020cvf}, where the lightest \stau-slepton's decay into a \(\tau\)-lepton and gravitino is usually late due to the feeble interaction. In the co-annihilation region of the constrained Minimal Supersymmetric SM, the lightest \stau may be long-lived if the mass-splitting between the \stau and the lightest neutralino, \ninoone, is smaller than the \(\tau\) mass~\cite{Ellis:2003cw,Jittoh:2005pq,Kaneko:2008re}.
A Feynman diagram for \stau pair production is shown in \cref{fig:staustau}. Long-lived \stau-sleptons may also arise in more complex cascade decays~\cite{Felea:2020cvf}.

Besides \(\stau\)-sleptons, the analysis is sensitive to long-lived charginos, and \Rhadrons. The lightest chargino, \chinoonepm, can be long-lived when it is almost mass-degenerate with the \ninoone, e.g.\ in anomaly-mediated SUSY-breaking (AMSB) models~\cite{Giudice:1998xp,Randall:1998uk} or in SUSY dark-matter models proposing pure higgsinos~\cite{Fukuda:2017jmk}. A diagram for \(\chinoonepm\!\chinoonemp\) production is shown in \cref{fig:c1c1}. Bounds on the \chinoonepm mass were set by many previous results, including searches that assume prompt \(\chinoonepm \to \W \ninoone\) decays and combining analyses in two- and three-lepton channels~\cite{SUSY-2019-09}. Constraints on long-lived \chinoonepm charginos decaying within the detector include those set in ATLAS searches for soft leptons and displaced tracks~\cite{HMBS-2024-65}, and in ATLAS and CMS searches for disappearing tracks~\cite{SUSY-2016-06,SUSY-2018-19,CMS-EXO-16-044,CMS-SUS-19-005,CMS-EXO-19-010,CMS-SUS-21-006,HMBS-2024-66}.

\Rhadrons are formed as composite states combining a long-lived gluino, top or bottom squark with SM gluons and quarks~\cite{Farrar:1978xj}. SUSY models predict such states when they involve a weak coupling, e.g.\ to a gravitino lightest SUSY partner in GMSB models~\cite{Dine:1981gu,AlvarezGaume:1981wy,Nappi:1982hm}, a small \(R\)-parity-violating coupling~\cite{Farrar:1978xj,Barbier:2004ez}, or suppression from very heavy intermediate particles, such as in split-SUSY models~\cite{Giudice:2004tc,ArkaniHamed:2004fb}. The constituent gluino or squark can be regarded as a heavy particle surrounded by a cloud of interacting, coloured SM particles.
A diagram for stable-gluino pair production is shown in \cref{fig:gogo}. Searches for \Rhadrons that have stopped in detector material and decay asynchronously with proton bunch crossings have constrained a wide range of \Rhadron lifetimes~\cite{SUSY-2013-03,CMS-EXO-12-036,CMS-EXO-16-004,SUSY-2018-15}.

Previous searches for singly charged SMPs using \tof and/or \dedx measurements were performed in the ATLAS experiment using datasets from \(pp\) collisions at 7~and 8~\TeV~\cite{SUSY-2010-03,SUSY-2011-03,SUSY-2012-01,SUSY-2013-22,SUSY-2014-09} and 13~\TeV~\cite{SUSY-2016-03,SUSY-2016-02,SUSY-2016-31,SUSY-2016-32,SUSY-2018-42,HMBS-2024-68}, as well as by the CMS Collaboration~\cite{CMS-TDR-08-001} at 7~and 8~\tev~\cite{CMS-EXO-10-011,CMS-EXO-11-022,CMS-EXO-12-026,CMS-EXO-13-006}, 13~\TeV~\cite{CMS-EXO-15-010,CMS-EXO-18-002} and 13.6~\tev~\cite{CMS-EXO-25-010}. The latest ATLAS analysis based on \dedx measured in the pixel detector and \tof measured by the hadronic calorimeter in the full Run~2 dataset excluded \Rhadrons lighter than \({\sim}2.2~\tev\) for a lifetime of \(3~\mu{\mathrm s}\). Charginos with masses smaller than 1.3~\tev and lifetime \(>100\)~ns were excluded, while \stau masses in the range of 200--560~\gev were excluded for lifetimes of 10~ns~\cite{HMBS-2024-68}. Detector-stable \stau-sleptons were excluded for masses up to 690~\gev in a \dedx-based CMS search~\cite{CMS-EXO-18-002}.

This paper is organised as follows. A brief description of the ATLAS detector is given in \cref{sec:detector} with emphasis on the muon spectrometer, followed by details of the dataset and simulated event samples in \cref{sec:datamc}. \Cref{sec:reconstruction} discusses the calibration of key observables, the track reconstruction and the velocity measurement. The analysis strategy and event selection are described in \cref{sec:selection}. \Cref{sec:bkg} explains the background estimation method and compares its estimates with data. Section~\ref{sec:syst} details the origin and estimation of systematic uncertainties. The results, including cross-section upper limits, are shown in \cref{sec:result}, and finally the conclusions are summarised in \cref{sec:conclusion}.


%
\section{ATLAS detector and timing measurements}
\label{sec:detector}

\newcommand{\AtlasCoordFootnote}{%
ATLAS uses a right-handed coordinate system with its origin at the nominal interaction point (IP)
in the centre of the detector and the \(z\)-axis along the beam pipe.
The \(x\)-axis points from the IP to the centre of the LHC ring,
and the \(y\)-axis points upwards.
Polar coordinates \((r,\phi)\) are used in the transverse plane,
\(\phi\) being the azimuthal angle around the \(z\)-axis.
The pseudorapidity is defined in terms of the polar angle \(\theta\) as \(\eta = -\ln \tan(\theta/2)\) and is equal to the rapidity
\( y = (1/2) \ln[(E + p_z)/(E - p_z)] \) in the relativistic limit.
Angular distance is measured in units of \(\Delta R \equiv \sqrt{(\Delta y)^{2} + (\Delta\phi)^{2}}\).}

The ATLAS detector~\cite{PERF-2007-01} at the LHC covers nearly the entire solid angle around the collision point.\footnote{\AtlasCoordFootnote} It consists of an inner tracking detector surrounded by a thin superconducting solenoid, electromagnetic and hadronic calorimeters, and a muon spectrometer incorporating three large superconducting air-core toroidal magnets.

The inner-detector system (ID) is immersed in a \qty{2}{\tesla} axial magnetic field and provides charged-particle tracking in the range \(|\eta| < 2.5\). The high-granularity silicon pixel detector covers the vertex region and typically provides four measurements per track, the first hit generally being in the insertable B-layer installed before Run~2~\cite{ATLAS-TDR-19,PIX-2018-001}. It is followed by the semiconductor tracker, which usually provides eight measurements per track. These silicon detectors are complemented by the transition radiation tracker (TRT), which enables radially extended track reconstruction up to \(|\eta| = 2.0\). The TRT also provides electron identification information based on the fraction of hits (typically 30 in total) above a higher energy-deposit threshold corresponding to transition radiation.

The calorimeter system covers the pseudorapidity range \(|\eta| < 4.9\). Within the region \(|\eta|< 3.2\), electromagnetic calorimetry is provided by barrel and endcap high-granularity lead/liquid-argon (LAr) calorimeters, with an additional thin LAr presampler covering \(|\eta| < 1.8\) to correct for energy loss in material upstream of the calorimeters. Hadronic calorimetry is provided by the steel/scintillator-tile calorimeter, segmented into three barrel structures within \(|\eta| < 1.7\), and two copper/LAr hadronic endcap calorimeters. The solid angle coverage is completed with forward copper/LAr and tungsten/LAr calorimeter modules optimised for electromagnetic and hadronic energy measurements, respectively.

The muon spectrometer comprises separate trigger and high-precision tracking chambers measuring the deflection of muons in a magnetic field generated by the superconducting air-core toroidal magnets. The field integral of the toroids ranges between \num{2.0} and \qty{6.0}{\tesla\metre} across most of the detector. Three layers of precision chambers, each consisting of layers of monitored drift tubes (MDTs), cover the region \(|\eta| < 2.7\), complemented by cathode-strip chambers in the forward region, where the background is highest. The muon trigger system covers the range \(|\eta| < 2.4\) with resistive-plate chambers (RPCs) in the barrel (\(|\eta| < 1.05\)), and thin-gap chambers in the endcap regions.

Precision tracking in the MS central region is provided by MDTs. Each MDT measures the drift time of electrons produced by the ionisation of gas by a passing charged particle. The MDT timing resolution for the electronics performance parameters of Run~2 is 230~ps~\cite{Arai:2008zzb}.
The distance of the particle's trajectory from the anode wire is then calculated from the known drift velocity and the drift time, assuming that the passing particle travels at the speed of light from the interaction point. This assumption is discarded for the purposes of this analysis, as discussed in \cref{sec:reconstruction}.

The RPCs in the MS barrel region~\cite{MDET-2019-01} provide precise timing information essential for triggering and for the identification of slow-moving charged particles. Each RPC features a narrow gas gap of \SI{2}{mm} formed by two parallel resistive bakelite plates. When a charged particle traverses the RPC detector, it ionises the gas between the RPC plates, inducing a signal, which is read out by \(\eta\)- and \(\phi\)-oriented copper strips. This allows both timing and two-dimensional position measurements.
The RPCs have a time resolution of \SI{1.8}{ns} before the offline calibration, reduced to \SI{1.7}{ns} after the calibration, discussed in \cref{sec:calib}. The digitised signal is sampled with \SI{3.125}{ns} granularity, allowing a precise \tof measurement. There are three layers of RPC doublets, i.e.\ six layers of gas gaps, for most stations except for the MS support region, where there are up to four layers. The overlap of large and small RPC panels increases the maximum number of hits per track to nine.

The luminosity is measured mainly by the LUCID-2~\cite{LUCID2} detector, which records Cherenkov light produced in the quartz windows of photomultipliers located close to the beam pipe.

Events of interest were selected by the first-level trigger system implemented in custom hardware, followed by selections made by algorithms implemented in software in the high-level trigger~\cite{TRIG-2016-01}. The first-level trigger accepted events from the \qty{40}{\MHz} bunch crossings at a rate close to \qty{100}{\kHz}, which the high-level trigger reduced in order to record complete events to disk at about \qty{1.25}{\kHz}.

A software suite~\cite{SOFT-2022-02} is used in data simulation, in the reconstruction and analysis of real and simulated data, in detector operations, and in the trigger and data acquisition systems of the experiment.


%
\section{Data and simulated event samples}
\label{sec:datamc}

Proton--proton collision data collected by the ATLAS detector between 2015 and 2018 are analysed in this search. After applying beam, detector, and data-quality criteria~\cite{DAPR-2018-01}, the total integrated luminosity of the dataset is \(\lumi\) with an uncertainty of 0.83\%~\cite{DAPR-2021-01}, obtained using the LUCID-2 detector~\cite{LUCID2} for the primary luminosity measurements.
\enquote{Tight} jet cleaning removes events where at least one jet is likely to be due to beam-induced backgrounds or detector noise, as these jets may affect the missing transverse momentum (\met) calculation~\cite{ATLAS-CONF-2015-029}. A primary vertex (PV) formed by at least two well-reconstructed tracks is required~\cite{ATL-PHYS-PUB-2015-026,IDTR-2021-01}. Events with at least one isolated track with \(\pt > 10~\gev\) are preselected.

Signal events and SM backgrounds produced in \pp\ collisions were simulated with various Monte Carlo (MC) generators. The effect of multiple interactions in the same and neighbouring bunch crossings (\pileup) was modelled by overlaying the simulated hard-scattering events with inelastic \(pp\) events generated with \PYTHIA[8.186]~\cite{Sjostrand:2007gs} using the \NNPDF[2.3lo] set of parton distribution functions (PDFs)~\cite{Ball:2012cx} and the A3 set of tuned parameters~\cite{ATL-PHYS-PUB-2016-017}. The MC events were weighted to reproduce the distribution of the average number of interactions per bunch crossing observed in the data.

The detector response was simulated by using the full ATLAS detector description~\cite{SOFT-2010-01} based on \GEANT~\cite{Agostinelli:2002hh}, and included the propagation
of \Rhadrons~\cite{ATL-PHYS-PUB-2019-019}. The simulated events were subsequently reconstructed in the same manner as the data.

\subsection{Signal processes}

Direct \stau, \chinoonepm and \gluino pair-production processes were considered as signal benchmarks, with the electroweak processes proceeding via Drell--Yan diagrams~\cite{Feng:2015wqa}.
All signal samples were generated using \MGNLO[2.6]~\cite{Alwall:2014hca} with up to two additional partons at leading order (LO) in quantum chromodynamics (QCD), and interfaced to \PYTHIA[8.2]~\cite{Sjostrand:2014zea} for parton showering and hadronisation.
The A14 set of tuned underlying-event and parton-shower parameters~\cite{ATL-PHYS-PUB-2014-021} was used with the \NNPDF[2.3lo]~\cite{Ball:2012cx} PDF set in the sparticle sample generation. The considered SMPs are assumed to live long enough to traverse the entire ATLAS detector volume without decaying. The \textsc{CKKW-L} merging scheme~\cite{Catani:2001cc,Hoeche:2009rj} was applied to
combine the matrix element with the parton shower.

The \stau pair samples assume two different \stauL and \stauR mixing scenarios: (a) a diagonal mixing matrix with the production of both left- (\stauL) and right-handed (\stauR) mass-degenerate \stau-sleptons, denoted by \stauLR; and (b) mixing between the chiral states, leading to two mass eigenstates (\stauone and \stautwo) contained in two separate samples. The \stau mixing angle \(\theta_{\stau}\) between the flavour eigenstates \(\stauL\) and \(\stauR\) and physical mass eigenstates is assumed to yield
\(\sin\theta_{\stau} = 0.959\). The (lighter) \stauone is mostly \stauR and the \stautwo is mostly \stauL, because \stauR has a smaller soft SUSY-breaking mass parameter than the \stauL at the electroweak scale~\cite{Martin:1997ns}.
Each produced \stau decays into a \(\tau\)-lepton and a nearly massless (\(10^{-7}\)~\gev) gravitino beyond the detector volume. The \stau masses range from 400~\gev to 700~\gev in 50~\gev steps, and then up to 1~\tev in 100~\gev steps.

The simulated samples of long-lived charginos, directly pair-produced in a `pure wino' AMSB scenario~\cite{Giudice:1998xp,Randall:1998uk},  consist of \(\chinoonepm\!\chinoonemp\) events.
The charginos may decay into a \ninoone and a charged pion with a typically small mass-splitting between the \chinoonepm and the \ninoone; in the generated samples \(m_{\chinoonepm} - m_{\ninoone} \approx 170~\mev\) and \(m_{\chinoonepm}\) ranges from 700~\gev to 1600~\gev in steps of 100~\gev.

Gluino pair production was simulated through gluon--gluon fusion and quark--antiquark annihilation within a simplified model inspired by a split-SUSY scenario~\cite{Giudice:2004tc,ArkaniHamed:2004fb}. The long-lived gluino, which carries colour, hadronises to form a colourless composite particle, the \Rhadron. Each gluino may decay into a stable \ninoone and two quarks via an extremely massive virtual squark, thus acquiring a long lifetime. In the MC samples, the gluino mass ranges from 1~\tev to 3~\tev in steps of 200~\gev, whilst the mass of the \ninoone is fixed at 100~\gev.

\subsection{SM samples}

Reconstructed \Zmumu, \Wmunu, \Wtaunu and semileptonic \ttbar events in data and simulation are used for studies of timing resolution, reconstruction and trigger efficiencies, and/or for validation purposes.
For the simulation of \Zmumu and \Wjets, with \Wmunu or \Wtaunu, the \POWHEGBOX[v1] MC generator~\cite{Nason:2004rx,Frixione:2007vw,Alioli:2010xd,Alioli:2008gx}, interfaced to \PYTHIA[8.186]~\cite{Sjostrand:2007gs}, was used at next-to-LO (NLO) accuracy in QCD with parameters set according to the \AZNLO tune~\cite{STDM-2012-23}. The \CT[10nlo] PDF set~\cite{Lai:2010vv} was used for the hard-scattering processes, whereas the \CTEQ[6L1] PDF set~\cite{Pumplin:2002vw} was used for the parton shower. The effect of QED final-state radiation was simulated with \PHOTOSpp[3.52]~\cite{Golonka:2005pn,Davidson:2010ew}. The \EVTGEN[1.2.0] program was used to decay bottom and charm hadrons.

The production of \ttbar events was modelled using the
\POWHEGBOX[v2]~\cite{Frixione:2007nw,Nason:2004rx,Frixione:2007vw,Alioli:2010xd} generator at NLO in QCD with the \NNPDF[3.0nlo]~\cite{Ball:2014uwa} PDF set, interfaced to \PYTHIA[8.230]~\cite{Sjostrand:2014zea}, with parameters set according to the A14 tune~\cite{ATL-PHYS-PUB-2014-021} and using the \NNPDF[2.3lo] set of PDFs~\cite{Ball:2012cx}. The decays of bottom and charm hadrons were performed by \EVTGEN[1.6.0].


%
\section{Track reconstruction and velocity measurement}
\label{sec:reconstruction}

In this analysis, two separate track reconstruction algorithms are used for different ranges of the particle velocity \(\beta\), defined as a fraction of the speed of light.
The standard muon reconstruction framework is efficient for fast particles with \(\beta \approx 1\), whereas for \(\beta<1\) a custom reconstruction algorithm using the hit timing forms the basis for determining the particle trajectory, and subsequently estimating its velocity.

\subsection{Muon and slow-track reconstruction}\label{sec:reco}

Muon track reconstruction is performed independently in the ID and MS, and a combined track is formed with a global re-fit that uses the hits from both the ID and MS subdetectors, taking into account the energy loss in the calorimeters.  Most muons are reconstructed by applying an outside-in pattern-recognition algorithm, in which the muons are first reconstructed in the MS and then extrapolated inwards and matched to an ID  track~\cite{PERF-2015-10,MUON-2018-03,MUON-2022-01}. Standard reconstruction assumes  \(\beta = 1\) in the MDT drift-time calculation, leading to  misreconstruction of slow-moving-particle tracks.

For efficient reconstruction of an SMP traversing the full detector, a dedicated tracking algorithm that treats \(\beta\) as a free parameter is used, reconstructing the so-called \emph{slow  tracks}.
ID tracks are extrapolated towards the MS, and MDT hits near the extrapolated track are fitted to form segments, with \(\beta\) treated as a free parameter, but common to the segments associated with the track. The \(\beta\) value that provides the best fit is the derived particle velocity.
An estimate of \(\beta\) from the MS RPCs is obtained from the measured \tof and distance from the interaction point. The estimates from the MDTs and the RPCs are combined to improve the \(\beta\) estimate. Velocity measurements are required to be consistent across MS stations (inner, middle, outer) and technologies (MDT, RPC). A final track fit is performed with the estimated \(\beta\), resulting in a combined-muon-like object and the associated \(\beta\) value and hits.
Re-fitting MDT hits with the resulting \(\beta\) hypothesis also increases the number of good segments found, and therefore the reconstruction efficiency. More information about the slow-muon reconstruction algorithm is provided in Refs.~\cite{Tarem_MuGirl,Tarem:2009zz,Tarem:2010zz,SUSY-2012-01}.

The slow-track reconstruction efficiency is measured in data and compared to the expectation from MC simulations. The MC-based efficiencies for reconstructing muons and SMPs as slow tracks are calculated by matching generated high-momentum \((\pt > 20~\gev)\) particle-level (\enquote{truth}) objects with reconstructed slow tracks, based on their angular proximity: \(\dR(\text{truth}, \text{slow}) < 0.05\) in the barrel region \((0.1<|\eta|<1.05)\), to avoid the central cleavage region. Muons with \(\beta \approx 1\) have comparable reconstruction efficiencies of \({\sim}96\%\) across different SM processes, i.e.\ \Zmumu, \Wmunu, \Wtaunu and \ttbar.
Slow SMPs with \(\beta>0.4\) are reconstructed with an efficiency higher than 92\%.

For data, the tag-and-probe method~\cite{TRIG-2016-01} is employed.  It selects events with a well-identified, well-measured muon as a reference (\enquote{tag}) to estimate the probability of reconstructing the other (\enquote{probe}) muon as a slow track. This is computed as the fraction of probe muon tracks that are reconstructed as slow tracks and spatially matched to the standard muon track within \(\dR < 0.05\).
The reconstruction efficiency obtained from data agrees well with that derived from MC events, leading to small \((\lesssim 3\%)\) two-dimensional correction factors versus \(\eta\) and \(\phi\) being extracted and applied to the slow-track reconstruction efficiency.

\subsection{RPC timing calibration and velocity calculation}\label{sec:calib}

To ensure optimal \(\beta\) resolution, a series of RPC timing calibrations~\cite{MDET-2019-01} are performed. A calibration at the RPC-strip level accounts for variations due to small differences in cable length and in adjusted time delay, thus correcting the offset to the expected value for a particle travelling at the speed of light. The width of a Gaussian function fitted to the residual distribution is taken as the uncertainty of the time measurements in the respective strip.

Time-dependent phase-shift variations between the ATLAS and LHC clocks are addressed through an independent correction of timing information for each LHC run, and separately for RPC \(\eta\) and \(\phi\) panels. The calibration results in a timing resolution of \SI{1.5}{ns} (\SI{1.9}{ns}) for \(\eta\)-strips (\(\phi\)-strips), which corresponds to a resolution of \SI{1.7}{ns} per RPC layer.

\begin{figure}[htp]
\centering
\subfloat[\label{fig:beta-reco-calib}]{
\includegraphics[width=0.45\textwidth]{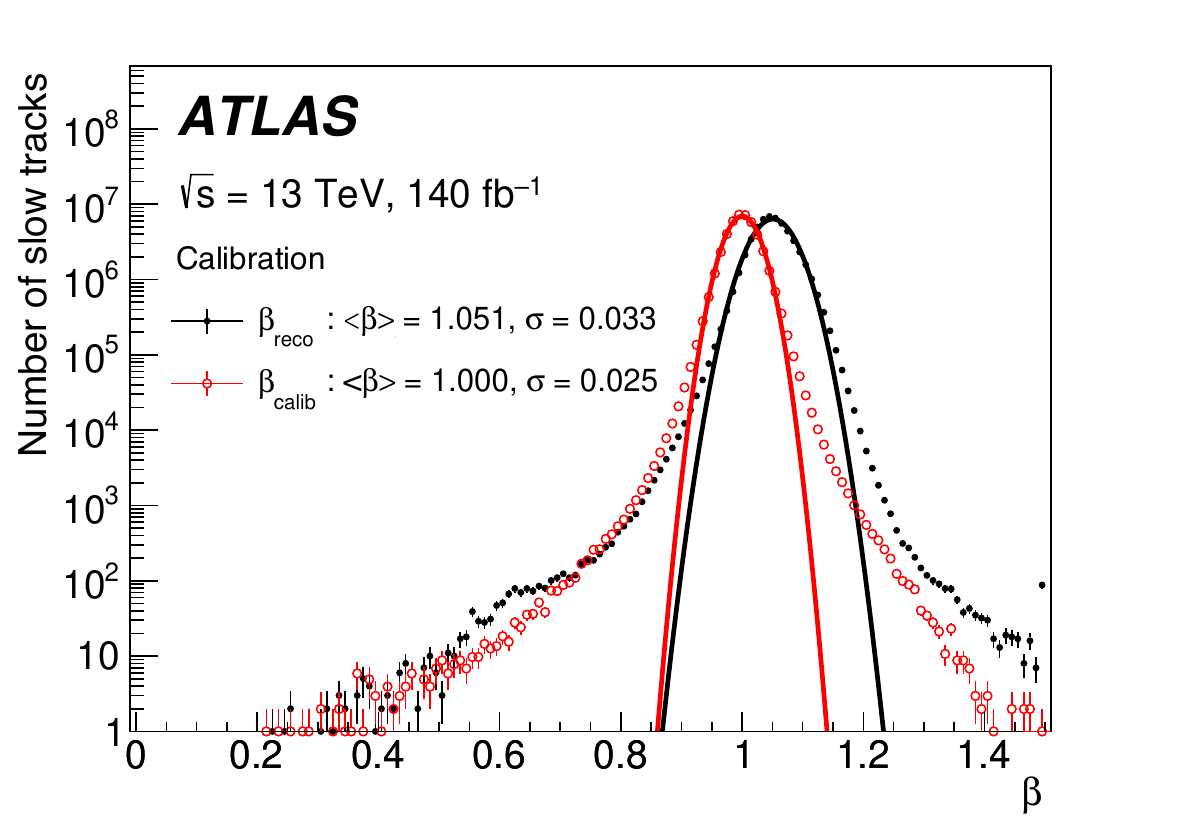}
}
\hspace{0.04\textwidth}
\subfloat[\label{fig:beta-calib-cut}]{
\includegraphics[width=0.45\textwidth]{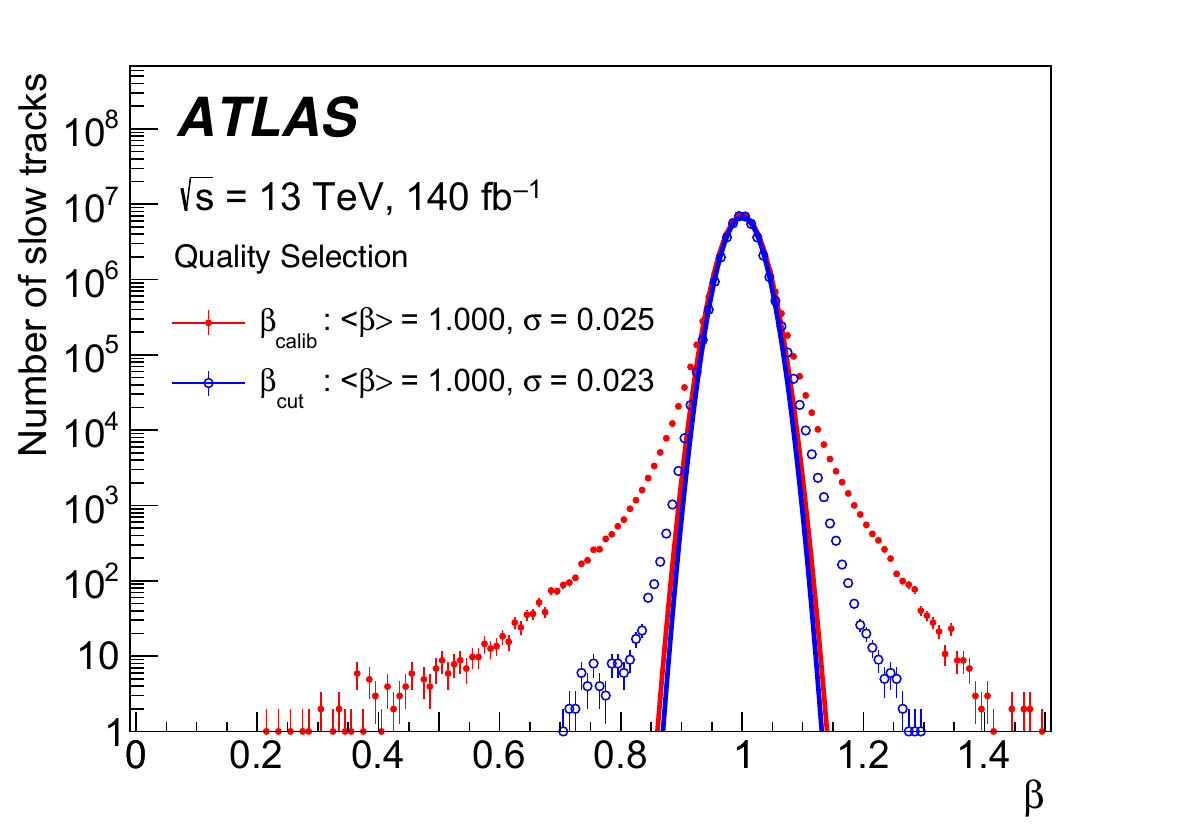}
}
\caption{\(\beta\) distributions in \Zmumu data samples fitted with Gaussian functions. \protect\subref{fig:beta-reco-calib} Comparison between \(\beta\) values from the  standard slow-track reconstruction algorithm (`reco') and the calibrated (`calib') values. \protect\subref{fig:beta-calib-cut} Comparison between \(\beta\) values before (`calib') and after (`cut') the fit-quality selection. The last bin includes the overflow.}
\end{figure}

The velocity is calculated separately for each hit, using the independent position and time measurements. Since a slow track typically traverses six RPC layers, a single \(\beta\) estimate is obtained through a least-squares fit to \(1/\beta\) values obtained from the individual RPC hits. The impact of the fit is studied in a \Zmumu data sample by applying the tag-and-probe method and selecting probe slow tracks having \(\pt > 10~\gev\), \(|\eta| < 2.5\) and at least two RPC hits.
As shown in \cref{fig:beta-reco-calib}, the resulting \(\beta\) resolution (0.025) is better than that obtained from the slow-track reconstruction (0.033). In addition, by imposing selection cuts on the minimum number of hits, the goodness of fit and the \(\beta\) uncertainty, discussed in \cref{sec:object} and listed in \cref{tab:object}, the distribution tails are significantly suppressed and the resolution is further improved to 0.023 (cf.\ \cref{fig:beta-calib-cut}). Any residual difference between MC events and data is tackled via a correction factor.

Finally, the timing values of the hits in the MC samples are convolved with a Gaussian function and two Breit--Wigner distributions to reproduce the resolution measured in data events. Data-period-dependent sets of function parameter values are obtained by using the tag-and-probe method to compare \(\beta\) values from \Zmumu MC events with those from data.  The process recovers in the MC samples the mean value of the \(\beta\) distribution seen in data, whereas the \(\beta < 1\) tails (relevant to the analysis) agree, within statistical uncertainties, between MC simulation and data. The \(\beta\) smearing is applied to the signal MC samples and the systematic uncertainty corresponding to the function parameter values is discussed in \cref{sec:syst-signal}.

\subsection{Object definition}\label{sec:object}

The analysis is based on reconstructed slow-track candidates, as well as standard reconstructed muons. The complete sets of selection criteria for muons and slow tracks are listed in \cref{tab:object}. Several requirements are applied to suppress non-collision backgrounds: high \pt, small transverse (\(d_0\)) and longitudinal (\(z_0\)) impact parameters, defined with respect to the PV~\cite{ATL-PHYS-PUB-2015-026,IDTR-2021-01}, and a cosmic-ray veto. The PV is defined as the reconstructed vertex with at least two tracks and with the highest \(\sum \pt^2\) of associated tracks. Cosmic-ray contamination is mitigated by rejecting tracks that have a matching counterpart in the opposite hemisphere, through the \(\dR_\text{cos}\) variable.\footnote{
\(\dR_\text{cos} = \sqrt{\left(\pi - |\Delta \phi|\right)^2+\left( \eta_1 + \eta_2 \right)^2}\)
with \(\eta_{1,2}\) the pseudorapidities of, and \(\Delta\phi\) the azimuthal angle between, the two particles.
}
This requirement against cosmic rays is applied to pairs of all possible track species: two slow tracks, two muons, and one slow track and a muon. A slow track and a muon  are considered to overlap when their angular separation in the \(\eta{-}\phi\) plane is small (\(\dR < 0.05\)); in such cases, the muon is discarded.

\begin{table}[htbp!]
\centering
\caption{Selection criteria for standard muons and for slow tracks.  The last requirement is applied to avoid double counting, since both slow tracks and muon tracks can be signal candidates.}
\label{tab:object}
\begin{tabular}{l c c}
\toprule
Selection criterion                   & Muons             & Slow tracks \\
\midrule
Transverse momentum            & \(>20~\gev\)              & \(>30~\gev\)  \\
Pseudorapidity                 & \(|\eta|<2.5\)            & \(0.1<|\eta|<1.05\)  \\ \hline
Muon identification            & \texttt{Medium}                  & --  \\
Muon isolation                & Tight, particle flow    & --  \\ \hline
Impact parameter               & \multicolumn{2}{c}{\(|\zosin|<0.5\) \& \(\dosig<3.0\)}   \\
Cosmic-ray veto  & \(\dR_\text{cos}(\mu_1, \mu_2)>0.04\) & \(\dR_\text{cos}(\text{slow}_1, \text{slow}_2)>0.04\) \\
& \multicolumn{2}{c}{\(\dR_\text{cos}(\text{slow}, \mu)>0.04\)} \\ \hline
\# RPC hits             & --                  &  \(>4\)~~~  \\
\(\beta\)-fit uncertainty          & --               &  ~~\(<0.11\) \\
\(\beta\)-fit \(\chindof\)      & --               &  \(< 2.2\)  \\    \hline
Overlap  & \multicolumn{2}{c}{If \(\dR(\text{slow}, \mu)<0.05\), remove muon \& keep slow track}  \\
\bottomrule
\end{tabular}
\end{table}

The \enquote{\texttt{Medium}} muon identification and \enquote{tight}, particle-flow-based isolation working points provide an efficiency and purity suitable for a wide range of analyses, while keeping the systematic uncertainties in the prompt-muon efficiency and background rejection small~\cite{MUON-2018-03}.

Tight constraints on \(\beta\)-fit variables are applied to ensure a reliably measured slow-track velocity, as demonstrated in \cref{fig:beta-calib-cut} discussed in \cref{sec:calib}. The selection efficiency of these criteria is estimated in \Zmumu MC events and in data samples, by tagging muons and probing reconstructed slow tracks. The efficiency correction factor is derived as the selection efficiency in data relative to that in MC events; similarly, an inefficiency scale factor is constructed from unselected slow tracks. Thus, two two-dimensional scale factors as a function of the slow-track \(\eta\) and \(\phi\) are obtained, one for selection efficiency and the other for inefficiency.
To extract signal particles with low speed, additional requirements on the \(\beta\), \pt and mass of the tracks are imposed as the last step of the event selection described in \cref{sec:offline}.


%
\section{Analysis strategy and event selection}
\label{sec:selection}

The analysis strategy is based on the definition of three dedicated signal regions (SRs), imposing requirements on the entire event and on the individual candidate tracks, fully covering the different track-reconstruction scenarios of the slow-particle pair production. \SRtwo is designed for events where both SMPs are reconstructed as slow tracks. \SRoneone and \SRonezero are optimised for cases where only one SMP is reconstructed as a slow track and the other is either reconstructed as a muon or not, respectively.
The one-slow-track SRs cover the cases where the second SMP may be reconstructed but not identified as a slow track or it does not fall in the RPC acceptance region.

\subsection{Triggers}\label{sec:trigger}

Events are selected online by single-muon triggers~\cite{TRIG-2018-01}, which are sensitive to particles with \(\beta > 0.65\) due to the timing window, as well as late-muon triggers, which are sensitive to particles with \(0.4 < \beta < 0.8\)~\cite{TRIG-2019-02}. The latter ones trigger on events with a high-\pt jet (\(> 50~\gev\)) or large \met (\(> 40~\gev\)) in the current bunch-crossing and a muon with \(\pt > 10~\gev\) in the next one, i.e.\ after the one where the corresponding \pp collision occurred. In addition, \MET triggers are used to compensate for inefficiencies in the muon trigger~\cite{TRIG-2012-03,TRIG-2019-04}.
The adopted unprescaled \MET and single-muon triggers impose \pt thresholds from 70 to 110~\gev on \met and 20 to 60~\gev on single muons, respectively, depending on the data-taking period. In the analysis, data events are selected by a logical OR of these three triggers.
Trigger efficiency scale factors are applied to each event according to a hierarchy of criteria based on trigger turn-on behaviour.

The efficiency with which single-muon triggers accept fast particles \((\beta \simeq 1)\) is calculated using muon tracks selected by the tag-and-probe method from simulated \Zmumu samples. The observed mismodelling of trigger performance in MC events is corrected by applying two-dimensional scale factors in \(\eta\) and \(\phi\), with associated uncertainties described in \cref{sec:syst-signal}. The single-muon trigger efficiency exceeds \(80\%\) for \(m_{\stau} \in [400,1000]~\gev\) and \(\beta>0.8\).

In \stau signal MC samples with \(400~\gev < m_{\stau} < 1~\tev\), the late-muon trigger has an efficiency of 20\%--50\% for \(0.45 < \beta < 0.7\). The impact of this trigger on the yield of a \stau sample with \(m_{\stau} = 500~\gev\) is around 12\%. The trigger-efficiency values are sensitive to observed RPC trigger-timing mismodelling in the MC simulation~\cite{MDET-2019-01}.
Hence, analytic \(\eta\)- and \(\beta\)-specific corrections based on the time interval needed for SMPs to reach the RPC planes are applied to the probability for SMPs to activate the RPC trigger.

Large \met values mainly originate from QCD initial-state radiation (ISR) resulting in a measured imbalance between ISR and SMPs whose momenta are not fully accounted for in the \met calculation: particles reconstructed in the MS are not accounted for in the \met trigger~\cite{TRIG-2019-01}, since it only takes into account energy deposited in the calorimeters. The \MET trigger efficiencies for data and \Wmunu MC samples show good agreement for relativistic particles, reaching a plateau at \(\met = 180~\gev\). For \stau-sleptons in the mass range 400--1000~\gev, travelling with velocities \(0.3 < \beta < 0.65\), the \MET trigger  efficiency is between 3\% and 8\%.

\subsection{Event selection}\label{sec:offline}

The complete definition of the SRs is given in \cref{tab:def_srs}. For the SRs with two tracks, i.e.\ \SRtwo and \SRoneone, opposite-sign tracks are required in order to match the targeted production processes, and the invariant mass of the two tracks, \mdt, is required to be sufficiently larger than the \(Z\)-boson mass \(m_Z\) to suppress the \(Z\) background. In the SR with one slow track (\SRonezero), the transverse mass\footnote{The transverse mass of the slow track and the \MET is defined as \(\mt = \sqrt{2 \pt \met (1-\cos\Delta\phi)}\), where \(\Delta\phi\) is the azimuthal angle between the track's \pt and the \met.} \mt is required to be outside a window around the \(W\)-boson mass \(m_W\). Additional cuts on the tracks' \(\beta\), \pt and mass are applied to select low-speed, heavy signal particles. The SMP mass is calculated as the ratio \(m = p / (\beta \gamma)\), where \(p\) is the track momentum and \(\gamma = 1/\sqrt{1-\beta^2}\) is the Lorentz factor.

\begin{table}[htb]
\caption{Definitions of the three signal regions. \(\sum Q\) denotes the sum of charges of the selected tracks. In the middle part, the lower-mass control regions and their bins are defined such that they meet all selection criteria apart from that for the slow-track mass, which is reversed. The low-mass validation regions are defined at the bottom of the table.}
\label{tab:def_srs}
\centering
\begin{tabular}{l c c c}
\toprule    \midrule
Selection            & \SRtwo       & \SRoneone   & \SRonezero        \\
\midrule
\# slow tracks        & \(=2\)                       & \(=1\) & \(=1\)   \\
\#  muons        & --                        & \(=1\) & \(=0\)   \\
\(\sum Q\) & \(=0\) & \(=0\)  & --         \\ \hline
\mdt & \(> 110~\gev\) & \( > 110~\gev\)  & --   \\ \hline
\mt               & -- & --                     & \(|\mt-m_W| > 20~\gev\) \\ \hline
Slow-track \(\beta\)    & ~\(<0.98\)\(^\mathrm{a}\) & ~\(<0.97\)  & ~\(<0.97\) \\
Slow-track \pt          & ~~\(>60~\gev\)\(^\mathrm{a}\)  & ~~\(>60~\gev\)  & ~~\(>60~\gev\)  \\
Slow-track mass         & \(>200~\gev\)\(^\mathrm{a}\) & \(>300~\gev\) & \(>400~\gev\) \\
Mass-bin edges [GeV] &  \([200, \infty]\)  & \([300, 400, 500, \infty]\)  & \([400, 500, 600, 700, \infty]\) \\
\midrule \midrule  %
& \CRtwo       & \CRoneone   & \CRonezero        \\
\midrule
Slow-track mass         & \(\min(m_1,m_2)<200~\gev\) & \(<300~\gev\) & \(<400~\gev\) \\
Mass-bin edges [GeV] &  \([50, 100, 200]\)  & \([50, 100, 200, 300]\)  & \([50, 100, 200, 300, 400]\) \\
\midrule \midrule
& \VRtwo       & \VRoneone   & \VRonezero        \\
\midrule
Slow-track mass         & \(<90~\gev\)\(^\mathrm{a}\) & \(<100~\gev\) & \(<100~\gev\) \\
\midrule\bottomrule
\multicolumn{4}{l}{\footnotesize{\(^\mathrm{a}\) These requirements apply to both slow tracks.}}    \\
\end{tabular}
\end{table}

In signal regions with enough background events, in particular the one-slow-track regions, the slow-track mass binning is refined to exploit the full shape information of the mass distribution through a binned fit, thereby improving the statistical sensitivity of the analysis~\cite{Cabrera:2011ds}. In this case, the bin width and edges are optimised to achieve the highest expected signal significance.
Regions with the same selection as the SRs except for the slow-track mass cut are referred to as pre-SRs and they are basically mass-inclusive versions of the SRs. Moreover, low-mass, binned control regions (CRs) are defined for estimating the normalisation of the background through a fit presented in \cref{sec:result}. Finally, validation regions (VRs) are defined to have very low track mass, to validate the mass distribution estimation (cf.\ \cref{sec:bkg-valid}).


%
\section{Background estimation}
\label{sec:bkg}

In principle, there is no irreducible SM background since known long-lived particles from the \(pp\) collisions have high speed, extremely close to that of light. The background comes mainly from muons with mismeasured \(\beta\) and is estimated in a fully data-driven way, since it is difficult to reliably model and estimate such detector effects with MC simulation.

The background estimation strategy is designed to determine two distinct components: the overall background yield and the mass distribution's shape.
Both elements involve the application of the ABCD method~\cite{ATL-PHYS-PUB-2026-014}, in which the plane of two uncorrelated variables is divided into regions~A, B, C, and D.
An initial estimate of the background normalisation in the region of interest~A is obtained through the ABCD method, as \(Y^\text{est}_\text{A} = Y_\text{B} Y_\text{C}/Y_\text{D}\), while the final yield is determined through a fit to the data in CRs defined in \cref{tab:def_srs} and discussed in \cref{sec:result}. The mass spectrum in region~A is determined by independently sampling the momentum and \(\beta\) distributions in regions~B and~C of the ABCD plane, respectively.

\begin{figure}[htp]
\centering
\subfloat[\label{fig:ABCD_1Slow}]{
\includegraphics[width=0.45\textwidth]{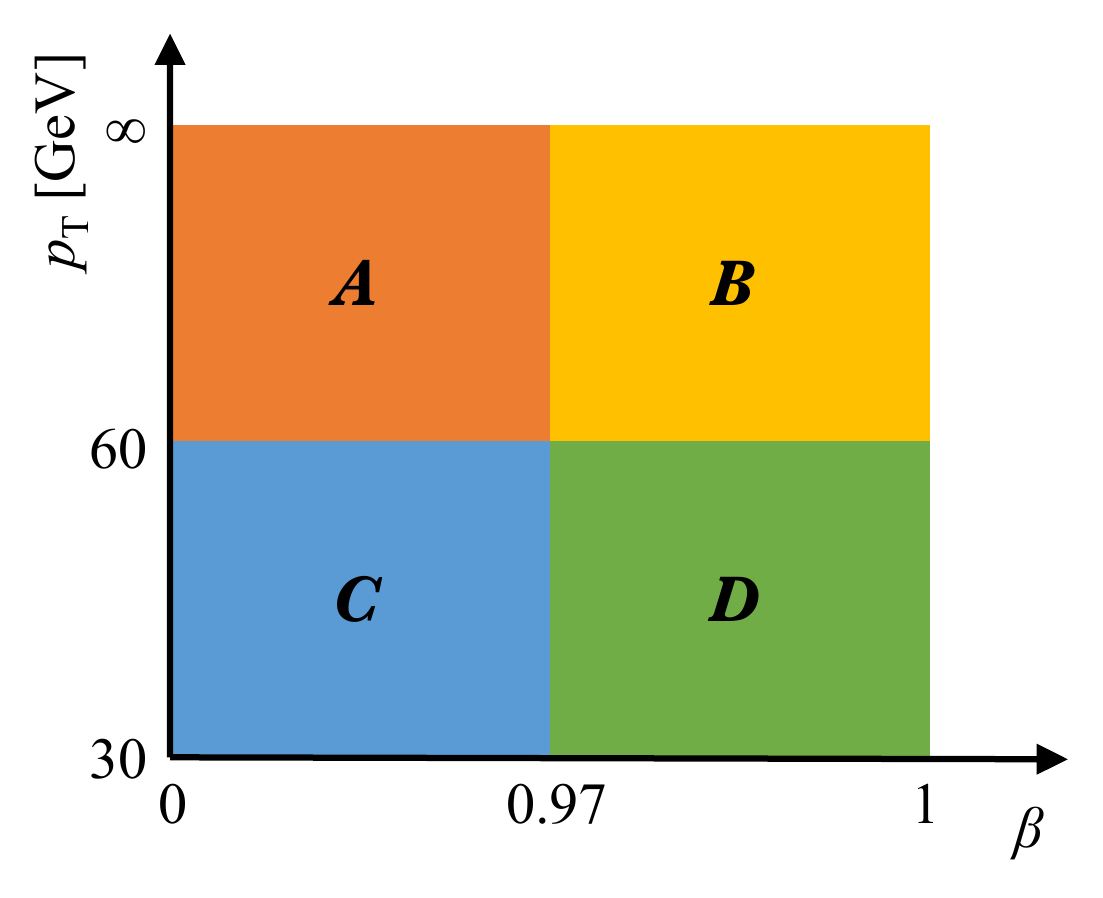} }
\hfill
\subfloat[\label{fig:ABCD_2Slow}]{
\includegraphics[width=0.45\textwidth]{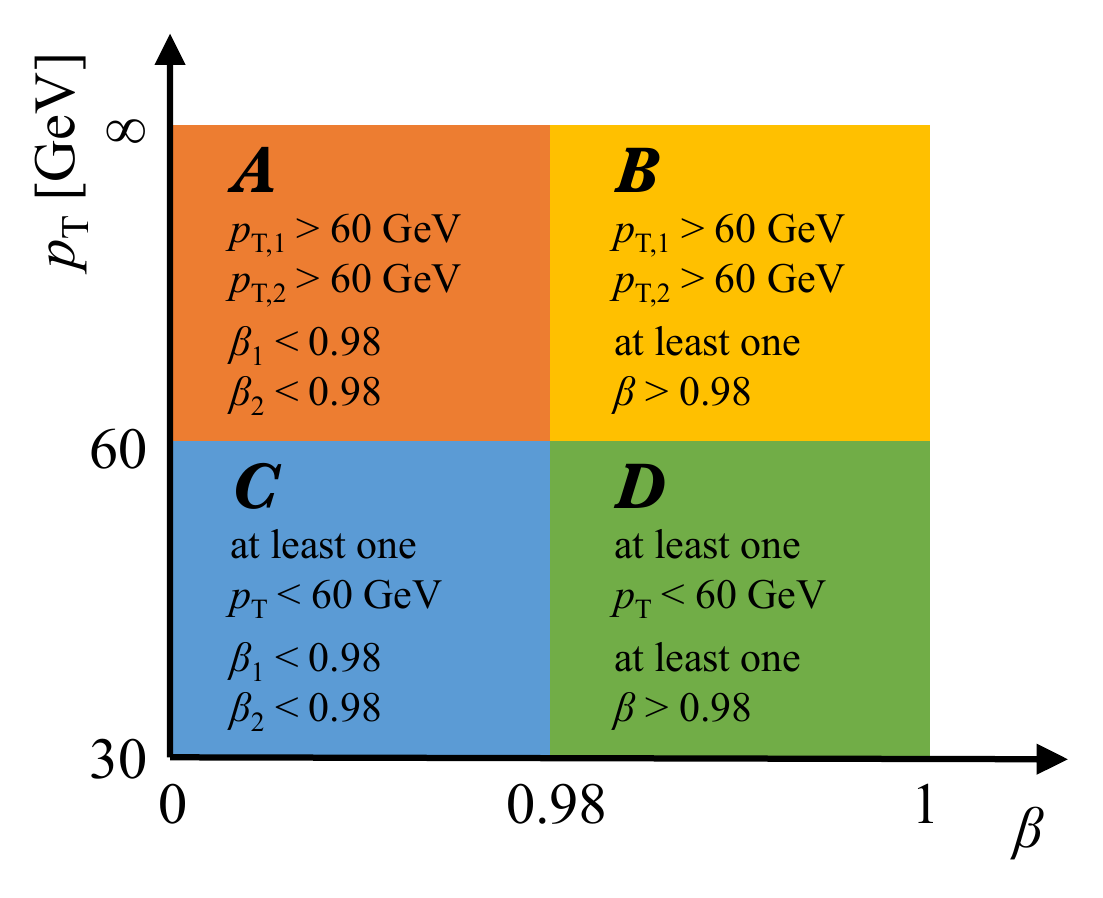} }
\caption{Illustration of the ABCD method for \protect\subref{fig:ABCD_1Slow} \oneone and \onezero, and \protect\subref{fig:ABCD_2Slow} \two.  The regions~A correspond to the pre-SRs that have the same \pt and \(\beta\) selections as the SRs, apart from the mass cut listed in \cref{tab:def_srs}.}
\label{fig:abcd}
\end{figure}

The ABCD plane is defined by the \pt and \(\beta\) of the slow track(s) as shown in \cref{fig:abcd}. The variable \pt is used instead of \(p\) so as to be in harmony  with trigger thresholds, object definitions, and event selection criteria. The ABCD regions are defined to be \emph{inclusive} in the mass(es) of the SMP candidate(s), so regions~A are the pre-SR regions discussed in \cref{sec:offline}, whereas regions~B, C, D serve as template regions. Potential correlation between the \pt and \(\beta\) in the background was tested in a region enriched in \(Z\) events.  The \(\beta\) distributions of slow tracks across different \pt slices indicate that \(\beta\) is independent of \pt.
In the two-slow-track selection, at least one candidate is required to fail the \pt or \(\beta\) criterion for region~A to ensure that there are large numbers of events in regions~B, C and D.

\subsection{Yield estimation}\label{sec:bkg-yield}

By applying the ABCD method, an initial estimate of the normalisation of the mass distribution in the pre-SRs can be obtained, whereas the final integral is determined in the fit, as discussed in \cref{sec:result}.
It is stressed that the regions~A, despite their role as pre-SRs, are not subject to any mass requirements and are therefore largely dominated by background events.

The event yields in the ABCD regions and the estimated  yield in regions~A, \(Y^\text{est}_\text{A}\), are presented in \cref{tab:bkg_sr} for the three pre-SRs. The uncertainties in \(Y^\text{est}_\text{A}\) quoted here are statistical only; systematic uncertainties are discussed in \cref{sec:syst-bkg}.
The derived pre-SR yields agree well with the measured data in regions~A, given that the systematic uncertainties are sizeable. Good agreement indicates that \(\beta\) and \pt are uncorrelated and, therefore, can be used to build a mass template following the procedure discussed in the next section.
The contamination of the regions~A by signal events is at most around 1\% for all signal models considered.

\begin{table}[hbt!]
\centering
\caption{Data yields in the regions~A, B, C and D  and data-driven estimate in the pre-SRs. Only statistical uncertainties are included in \(Y^\text{est}_\text{A}\).}
\label{tab:bkg_sr}
\begin{tabular}{l r r r r r}
\toprule
Pre-SRs & \(Y_\text{B}\) & \(Y_\text{C}\) & \(Y_\text{D}\) & \(Y^\text{est}_\text{A}\)   & \(Y_\text{A}\) \\
\midrule
\two    & 91\,238 & 5026 & 135\,996 & 3370 \(\pm\) \phantom{0}50 & 3548 \\
\hline
\oneone & 402\,655 & 46\,523 & 458\,226 & 40\,880 \(\pm\) 210 & 39\,577 \\
\hline
\onezero & 12\,163\,167 & 6204\,879 & 63\,887\,100 & 1\,181\,320 \(\pm\) 600 & 1\,182\,081 \\ \bottomrule
\end{tabular}

\end{table}

\subsection{Mass distribution shape}\label{sec:bkg-mass}

To estimate the shape of the mass distribution in the pre‑SRs (regions~A), the momentum (\(p\)) and \(\beta\) distributions are sampled from the regions~B and C, respectively,  and used to build a mass template for the slow tracks in region~A.\footnote{Any track with \(p\) satisfying region-B's requirement and \(\beta\) satisfying region-C's requirement will necessarily be in region~A.} Since the number of events in these extracted distributions can be rather low, particularly in the tails of the distributions, where the signal is expected to appear, the histograms are partially replaced with a functional form fitted to subranges of the full distributions~\cite{ATL-PHYS-PUB-2020-028}.
The \(p\) and \(\beta\) distributions for \SRtwo are two-dimensional to account for the two tracks, distinguished by charge and denoted by `1' and `2'.

\begin{figure}[htp]
\centering    \subfloat[\label{fig:p_fit_function_B_1slow1mu}]{
\includegraphics[width=0.45\textwidth]{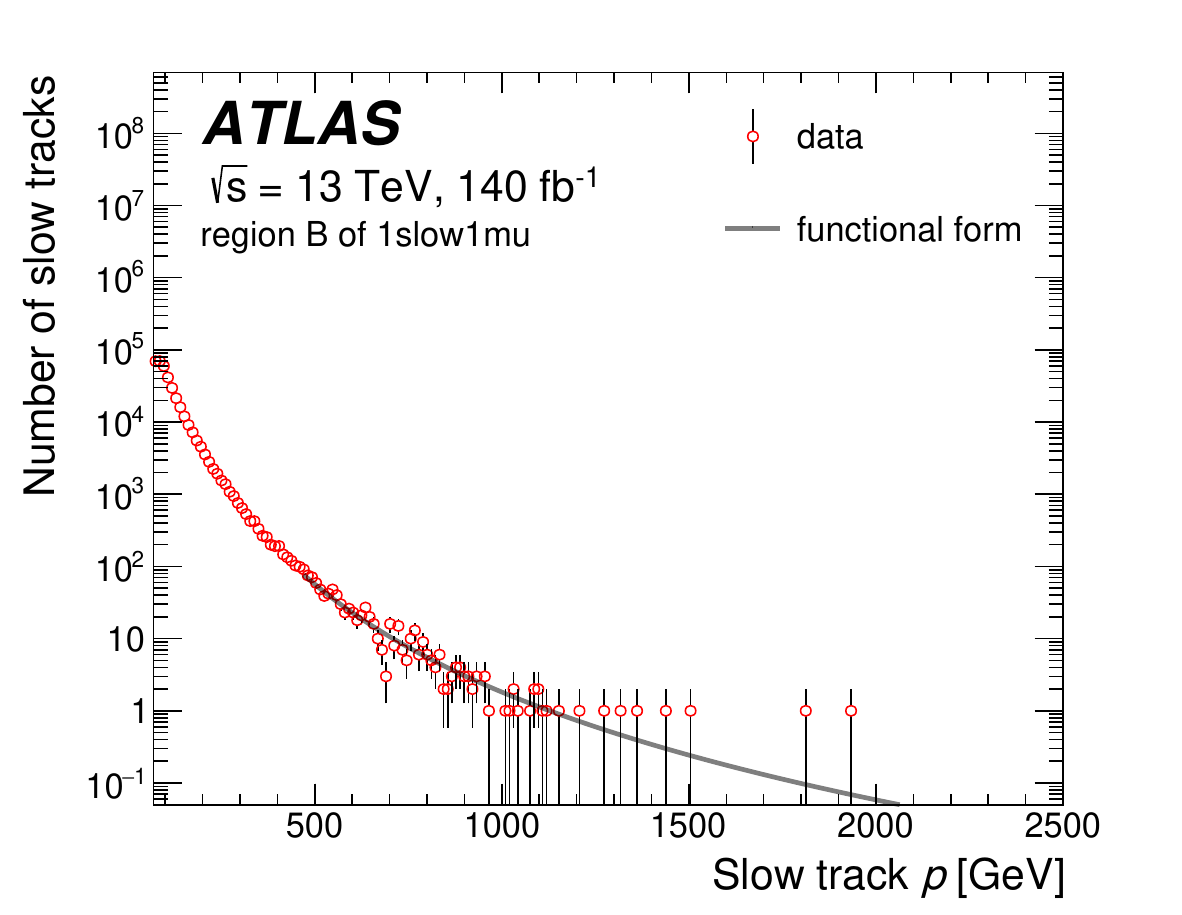} }
\hspace{0.04\textwidth}    \subfloat[\label{fig:beta_fit_function_C_1slow1mu}]{
\includegraphics[width=0.45\textwidth]{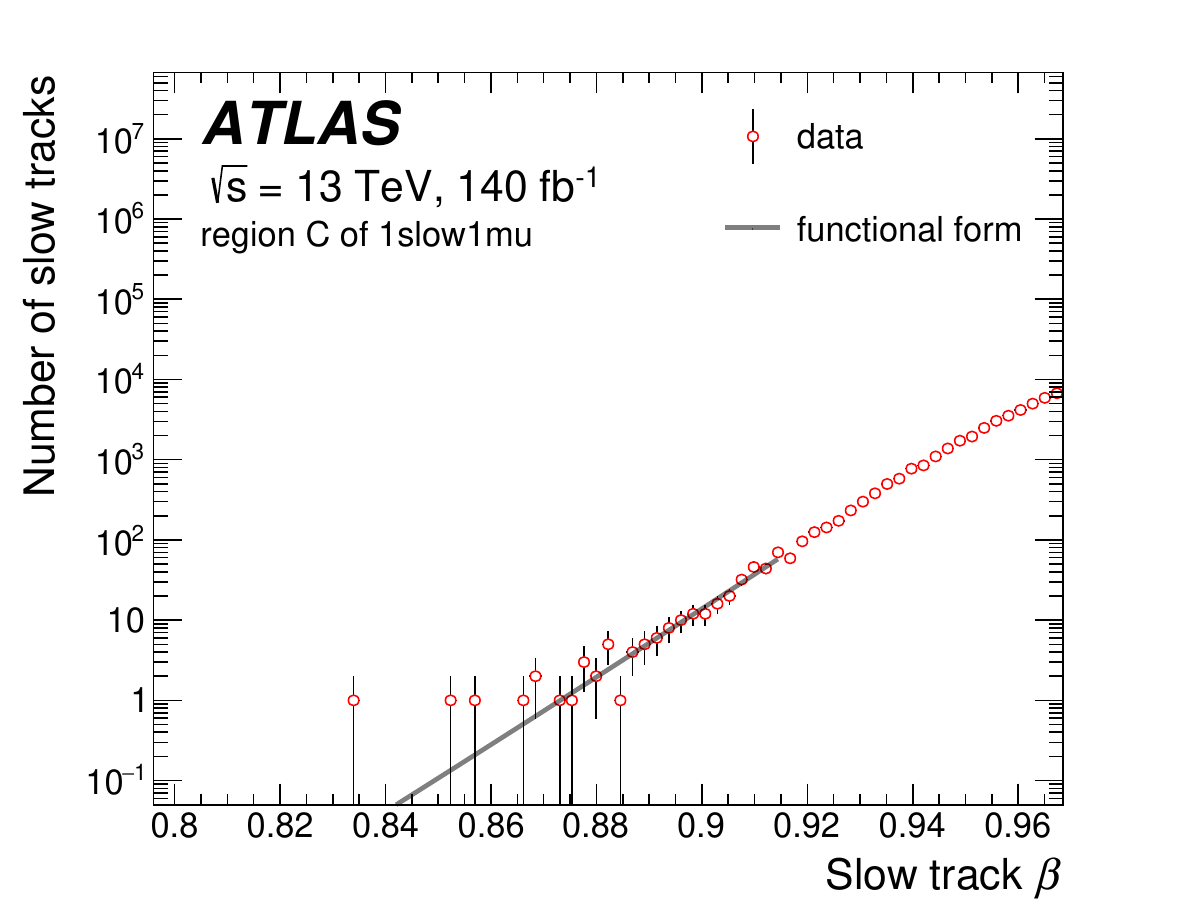} }
\caption{Data yields in \protect\subref{fig:p_fit_function_B_1slow1mu} region~B and \protect\subref{fig:beta_fit_function_C_1slow1mu} region~C, from which \(p\) and \(\beta\) distributions are sampled, respectively, to build the mass distribution in region~A of the \oneone selection. The tails of the distributions are replaced by the respective functional forms, the applicable ranges of which are drawn.  }
\end{figure}

In the one-track SRs, to describe the \(\beta\) tails, a one-sided Crystal Ball function is used to fit the distributions in regions~C. To describe the \(p\) tails in  regions~B, a power-law function is used. For the \oneone selection the resulting fits for the \(p\) (region B) and \(\beta\) (region C) distributions, as well as the corresponding data yields, are shown in \cref{fig:p_fit_function_B_1slow1mu} and \cref{fig:beta_fit_function_C_1slow1mu}, respectively.
In these plots the functional forms are shown only in the subranges in which they are used, i.e.\ \(p>460~\gev\) and \(\beta < 0.915\), while the fit ranges are \([300,2500]~\gev\) and \([0.75,0.98]\), respectively.

\SRtwo presents a more complicated case, not only due to having fewer events, but also because of potential correlations between the variables' values for the two tracks.
The main background in \SRtwo consists of \Zmumu events, so any \(\beta\) measurement lower than 0.98 is a (rare) random mismeasurement and can be assumed to be independent of the two slow tracks in the events. Therefore, in the two-dimensional \(\beta\) distribution, the product of two (one-sided) Crystal Ball functions is used to describe poorly populated bins. By contrast, the momenta of the two tracks, \(p_1\) and \(p_2\), are correlated because they are produced back-to-back in the \(Z\) rest frame. In this case the tails are replaced by an exponential function of a polynomial:
\begin{equation}
f(p_1,p_2) = \ \exp(c_{00} + c_{10} p_1 + c_{01} p_2 + c_{11}  \sqrt{p_1 p_2} + c_{20} p_1^2 + c_{02} p_2^2 + c_{22} p_1 p_2 ), \nonumber
\end{equation}
which includes two correlation terms \(c_{11} \sqrt{p_1 p_2}\) and \(c_{22} p_1 p_2\). This function was chosen because it combines the flexibility of a polynomial with the positivity, smoothness, and asymptotic behavior of an exponential.

Sampling the aforementioned \(\beta\) and \(p\), or \((\beta_1,\beta_2)\) and \((p_1,p_2)\), distributions or the functional forms in the tails, allows the background pre-SR mass distributions to be calculated as \(m=p/(\beta\gamma)\).
The resulting generated samples of background tracks are then normalised to the background yields estimated using the ABCD method, described in \cref{sec:bkg-yield}.

However, the ABCD regions are defined with a \pt selection, whereas the variable actually sampled in the regions is the momentum \(p = \pt\cosh\eta\), thereby introducing an \(\eta\)-dependent threshold artefact in the background estimation. The effect manifests in the very low `depleted' mass region (slow-track mass less than about 30~\gev), where the background prediction underestimates the data.\footnote{Another kinematic feature stemming from the definition of regions~A, is that no events with slow-track mass values below 15~\gev (10~\gev) are observed for the one-slow-track (two-slow-track) selection.}

By repeating the same estimation procedure as above in \(\eta\) bins having boundaries [0, 0.25, 0.4, 0.55, 0.7, 0.8, 0.9, 1.05] and with no tail extrapolations, the yield fraction in the depleted region, \(f_\text{depleted}\), is calculated for each of the pre-SRs: 69\% (\two), 61\% (\oneone), 64\% (\onezero), where the depleted range is defined as \(m<30~\gev\) for \oneone and \onezero, and \(m<25~\gev\) for \two.
When constructing the final mass estimate in the \(\eta\)-agnostic procedure with the tail extrapolation, the distribution of tracks with a mass above 30~\gev (25~\gev in \two) is normalised to \(Y_\text{A}^{\text{est}}  ( 1 - f_\text{depleted} )\). The depleted region is then replaced by the corresponding \(\eta\)-aware distribution and weighted to \(Y_\text{A}^{\text{est}} f_\text{depleted} \).

\subsubsection{Validation}\label{sec:bkg-valid}

The mass estimation template method is validated in dedicated low-mass VRs, listed in \cref{tab:def_srs}: \VRtwo (\VRoneone and \VRonezero) are defined with the same selection criteria as the corresponding SRs, apart from the mass, which is required to be \(m_{1,2}<90~\gev\) (\(m<100~\gev\)).

\begin{figure}[hbt!]
\centering
\subfloat[\label{fig:VR2slow-trk1}]{
\includegraphics[width=0.45\textwidth]{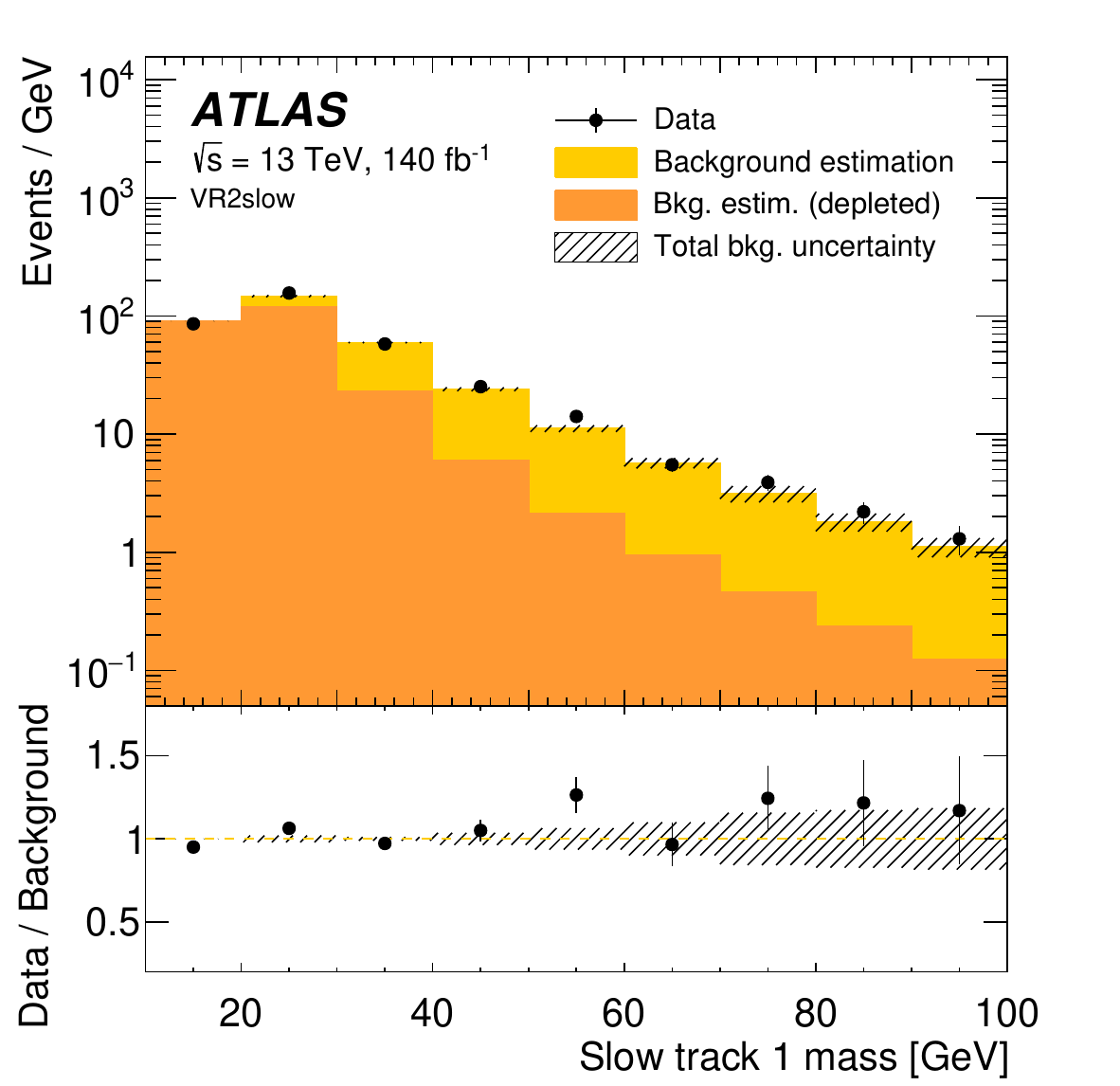}
}\\
\subfloat[\label{fig:VR1slow1mu}]{
\includegraphics[width=0.45\textwidth]{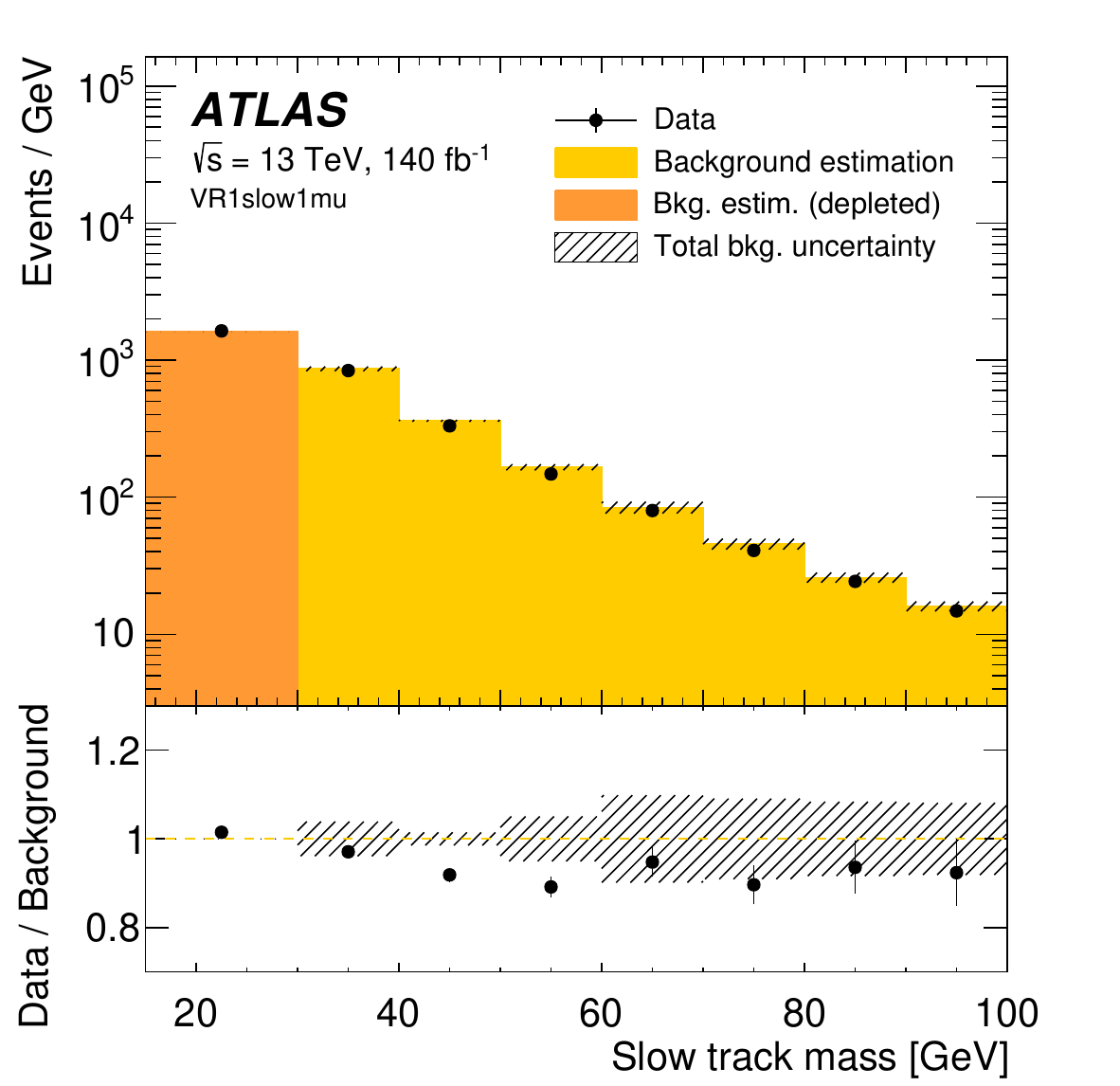}
}\hspace{0.04\textwidth}
\subfloat[\label{fig:VR1slow0mu}]{
\includegraphics[width=0.45\textwidth]{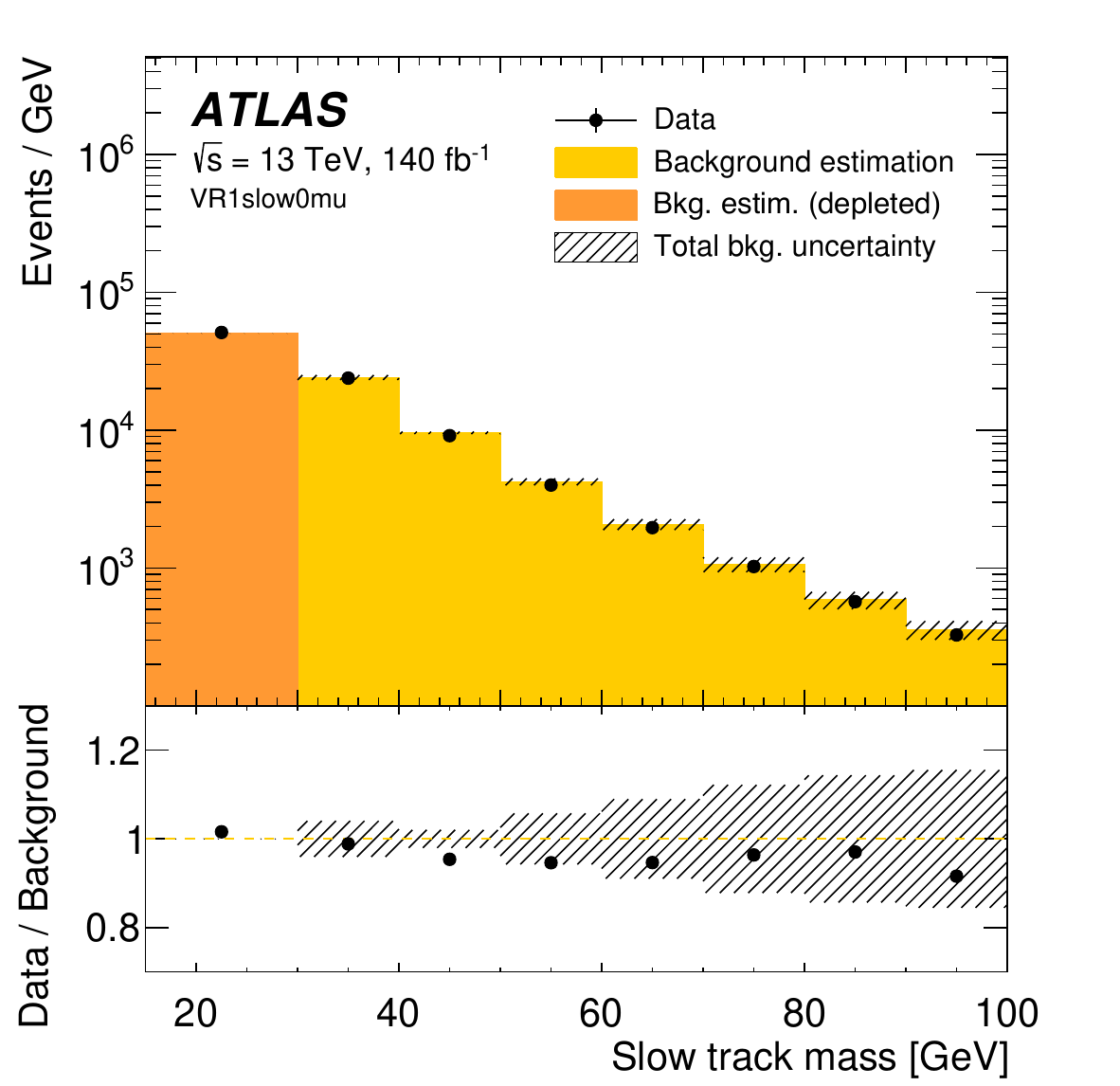}
}
\caption{Mass distributions (yellow) in the \protect\subref{fig:VR2slow-trk1} \VRtwo (track~1),  \protect\subref{fig:VR1slow1mu} \VRoneone, and \protect\subref{fig:VR1slow0mu} \VRonezero for data and the data-driven background estimate. The depleted ranges are also highlighted (orange). The uncertainties include variations of the \(\eta\) range in which the background estimation is performed and others resulting from sampling the original histogram in the distribution tails (discussed in \cref{sec:syst-bkg}). The lower panels show the ratio of the data to the background prediction.}
\label{fig:VR-low-mass-1}
\end{figure}

For each of the three VRs, the estimated shape of the mass distribution is in good agreement with the data in the VR, as shown in \cref{fig:VR-low-mass-1}. A compatibility test applied to the data and the background estimate yields \(p\)-values larger than  0.71. Variations of the \(\eta\) range in which the background estimation is performed and others resulting from sampling the original histogram in the distribution tails (cf.\ \cref{sec:syst-bkg}) are included in the uncertainties. The figure also highlights the depleted ranges, the yields of which were corrected through an \(\eta\)-aware background estimation in \cref{sec:bkg-mass}. For the \two selection, the very-low-mass histogram for one slow track extends to \(m>25~\gev\) due to the other selected slow track satisfying the requirement \(m<25~\gev\).

The full range of the mass-distribution estimate was further validated in dedicated VRs added to enhance the  \Zmumu, \ttbar and \Wjets populations, requiring two selected slow tracks, one slow track and a muon, or one slow track and no muon. The background estimate is derived in the same way as for the pre-SRs, by defining an ABCD plane and sampling \(p\) and \(\beta\) from regions~B and C. The tail extrapolation and the low-mass yield correction are applied in the same way as in the pre-SRs. These VRs are populated by events with reconstructed masses up to \({\sim}150\)--\(300~\gev\) and show good agreement between data and the background estimate.

Given that the mass-inclusive yields in regions~A show good agreement with data (cf.\ \cref{sec:bkg-yield}), the full mass range has been validated in VRs, and the low-mass behaviour has been verified, there is sufficient confidence in the high-mass background yield estimate. As described in \cref{sec:result}, the exact normalisation of the final background estimates in the SRs is obtained from a fit in the full mass range.


%
\section{Systematic uncertainties}
\label{sec:syst}

The dominant uncertainties come from the data-driven background estimation, followed by the slow-track selection efficiency and the signal cross-section. Other uncertainties are related to the integrated luminosity, the \pileup modelling in simulation, the muon identification and isolation, and the statistical size of the MC samples. Of those uncertainties, the ones related to the muon reconstruction and selection (1\%--7\%) and the ones related to the trigger (3\%--8\%) have the largest impact on the final results.

\subsection{Theoretical modelling}

The cross-section for each \stau\!\stau\ and \chinoonepm\!\chinoonemp process is calculated at NLO in the strong coupling constant with threshold resummation
of next-to-leading logarithms (NLL)~\cite{Beenakker:1999xh,Bozzi:2007qr,Fuks:2013vua,Fuks:2013lya,Fiaschi:2018xdm} with \textsc{Resummino\,v3.1.2}~\cite{Fiaschi:2023tkq}.
For \gluino\!\gluino production the nominal cross-section values  are calculated at NLO with resummation of NLL~\cite{Borschensky:2014cia}. The cross-section uncertainties are taken from an envelope of cross-section predictions using different PDF sets and factorisation and renormalisation scales. Their values, displayed in the final exclusion-limit plots as a band around the theoretical prediction, span the ranges 2\%--7\%, 8\%--11\% and 14\%--48\% for \(\stau\)-sleptons, charginos and gluinos, respectively.
The uncertainty for gluino pair production is larger than those for the electroweak processes, primarily because of the uncertainty in the strong coupling constant.

The \MET triggers rely on a measured imbalance of transverse momentum originating from ISR. The effect of mismodelling the ISR is assessed by generating alternative generator-level signal MC samples
with the factorisation and renormalisation scales, \textsc{CKKW-L} merging scale, parton-shower tuning and radiation~\cite{ATL-PHYS-PUB-2014-021} varied from the nominal settings. Then, weights depending on the modelled signal mass and the sparticles' \pT are calculated from the differences between the samples with scale variations and the nominal samples. The impact of the ISR jet uncertainty to the results ranges from 1\% to 6\%.

\subsection{Expected signal}\label{sec:syst-signal}

As discussed in~\cref{sec:trigger}, the trigger efficiency for single- and late-muon triggers in the simulation is corrected by applying two-dimensional \(\eta{-}\phi\) event weights to match the efficiency observed in data. The validity of this method is verified in dedicated VRs. The residual discrepancies between data and simulation lead to a systematic uncertainty of 10\% being assigned to the \(\eta{-}\phi\) event weights. For slowly moving particles, the efficiencies of both the single-muon and late-muon triggers are rescaled according to the estimated functions by applying \(\eta\)- and \(\beta\)-dependent weights, as discussed in \cref{sec:trigger}. The resulting systematic uncertainties introduced in the reweighting process amount to 6.6\% and 9.1\% for single-muon and late-muon triggers weights, respectively.

Additional weights to correct for the mismodelling of slow-track reconstruction (cf.\ \cref{sec:reco}) in the simulation were applied to dedicated VRs with one or two \texttt{Medium} muons in a MC \Zmumu sample. The efficiency discrepancies between data and weighted MC samples are small and mostly uniform across muon \(\eta\), \(\phi\) and \pt, and a 1\% variation of the correction factors is assigned as a systematic uncertainty.
Similarly, for the slow-track selection efficiency, discussed in \cref{sec:object}, validation regions are defined by loosening the slow-track definition criteria in \cref{tab:object}, leading to an estimated systematic uncertainty of 7\% in the correction factors.

The slow-track \(\beta\) smearing applied in MC samples (cf.\ \cref{sec:calib}) influences the acceptance of simulated signal events. The function parameter values are increased and decreased by 10\% and the difference between the nominal signal yield and that with shifted parameter values is taken as a systematic uncertainty. This uncertainty is propagated to the mass determination, calculated as \(p/(\beta \gamma)\).

A further 10\% global systematic uncertainty is assigned to the mass distribution yield for the mass modelling in MC simulation, as inferred from a comparison between the mass distributions in \Zmumu MC samples and data.

\subsection{Background estimation}\label{sec:syst-bkg}

To assess the dependence of the background estimate on the definition of the ABCD regions (i.e.\ the thresholds defining the regions), the yield estimation is repeated after adding a masked region along those dividing lines.
The events in the masked regions are then excluded from any of the subregions. Several combinations of masked regions were tested.
In all three regions (\two, \oneone and \onezero), all resulting variations are below 8\% at the pre-SR level and at most 14\% at the SR level.

As discussed in \cref{sec:bkg-mass}, the \pt cut on the slow tracks constrains the minimum possible momentum as a function of \(\eta\), thus introducing an \(\eta\) dependency of \(p\).
This consideration combined with the \(\eta\)-range-dependent resolution of the \(\beta\) distributions, leads to the \(\beta\) and the momentum having an indirect correlation through \(\eta\). This \(\eta\)-dependence uncertainty, which only affects the shape of the background estimate, not the normalisation factor, is assessed by re-deriving the background estimate described in \cref{sec:bkg-mass}, including the replacement functional forms, in the lower and upper half of the \(\eta\) range and taking the difference as the uncertainty. These variations have an effect of 14\%--70\% on the SR yields, resulting to a small impact on the limits due to the low background.

To assess the uncertainty from the introduction of the tail replacement methods, the background mass estimation is performed  with the original histograms of the \(p\) and \(\beta\) distributions in regions~B and~C, without the tail replacements described in
\cref{sec:bkg-mass}. This variation gives an uncertainty in the SR yields ranging from 30\% to 57\%, yet it has a subdominant impact on the final result.


%
\section{Results and interpretation}
\label{sec:result}

The statistical analysis is based on a likelihood ratio test, with likelihood functions defined using Poisson probability distributions derived from event counts in the mass-binned CRs and SRs. In addition to the signal strength, three background normalisation factors are introduced (one for each region), scaling the total estimated background in each of the three regions.

Once the likelihood fit is performed, the normalisation of the simulated-background estimate, \(Y^\text{est}_\text{A}\), is corrected to the actual observed data in the considered mass range. %
The background normalisation factors in the one-slow-track regions are close to unity (0.91 for \oneone and 0.94 for \onezero), confirming the good closure for the background estimate \(Y_\text{A}^\text{est}\) seen in \cref{tab:bkg_sr}.
The largest correction to \(Y_\text{A}^\text{est}\) (1.24) is extracted in the \two  region, which is the region with the largest deviation from data in the yields comparison of  \cref{tab:bkg_sr}. Since the three lower-mass bins that constitute the CRs defined in \cref{tab:def_srs} are statistically dominant, they  drive the determination of the background normalisation factors. The sensitivity to signal is driven by the very low event counts in the high-mass bins.

The systematic uncertainties are included as nuisance parameters representing the widths of Gaussian functions, except for the MC statistics, which use Poisson constraints~\cite{Rolke:2004mj}.
Since the background estimation systematic uncertainties refer to the shape of the background mass distribution, they are correlated across the mass bins, except for the \(\eta\)-dependence uncertainty, which is conservatively taken to be uncorrelated. The relative difference between the nominal result and the result obtained after excluding an uncertainty defines its impact.
An overview of the relative impact of each systematic uncertainty (or group of uncertainties) on the results for five representative signal models is shown in \cref{tab:uncertain}. The CRs constrain the overall normalisation, so the fit reduces the impact of some of the shape uncertainties on the final limits. In general, the slow-track selection and the mass mismodelling uncertainties are the most impactful, while only in the \Rhadron case the signal cross-section uncertainty becomes dominant.

\begin{table}[htbp!]
\centering
\caption{Summary of the impact (in \%) of systematic uncertainties on the observed upper limits on the cross-section at representative mass points. The impact of an uncertainty is defined as the relative difference between the nominal result and the result obtained after excluding that uncertainty. The background estimation uncertainty includes contributions from the ABCD definition, the \(\eta\) dependence, and the tail replacement.
The nuisance parameters are fixed to their best-fit values. All SRs are statistically combined. }
\label{tab:uncertain}
\begin{tabular}{l r r r r r}
\toprule
Source   & \stauLR\stauLR & \stauone\!\stauone & \stautwo\!\stautwo & \chinoonepm\!\chinoonemp & \gluino\!\gluino \\
& \(800~\gev\) & \(600~\gev\) & \(700~\gev\) & \(1200~\gev\) & \(2000~\gev\) \\
\midrule
Slow track selection      & 10.3 & 10.1 & 10.2 &  9.7 &  7.5 \\
Slow track reconstruction &  1.5 &  1.4 &  1.4 &  1.4 &  1.1 \\ \hline
Mass mismodelling         &  8.0 &  8.0 &  8.0 &  8.0 &  8.0 \\
\pt mismodelling           &  7.0 &  7.0 &  7.0 &  7.0 &  7.0 \\ \hline
Trigger                   &  6.9 &  7.9 &  6.6 &  4.4 &  2.7 \\ \hline
Muon track identif., isolation  &  7.2 &  6.0 &  6.8 &  5.8 &  1.4 \\ \hline
Background estimation     &  4.9 &  6.0 &  5.2 &  3.9 &  2.2 \\
Background normalisation  &  1.4 & <1.0 & <1.0 & <1.0 & <1.0 \\ \hline
ISR                       &  1.7 & <1.0 &  1.1 &  3.8 &  5.8 \\
\hline
Pile-up                   & <1.0 & <1.0 & <1.0 & <1.0 & <1.0 \\
Luminosity                & <1.0 & <1.0 & <1.0 & <1.0 & <1.0 \\
Simulation statistics           &  1.1 &  2.1 &  1.3 &  1.4 &  2.9 \\ \hline
MC \(\beta\) smearing       & <1.0 & <1.0 & <1.0 & <1.0 & <1.0 \\
\midrule
Total       &         18.5     & 18.3 &  18.9 & 16.8 & 14.6 \\
\bottomrule
\end{tabular}

\end{table}

\begin{figure}[htb!]
\centering
\subfloat[\label{fig:SRA_postFit}]{
\includegraphics[width=0.45\textwidth]{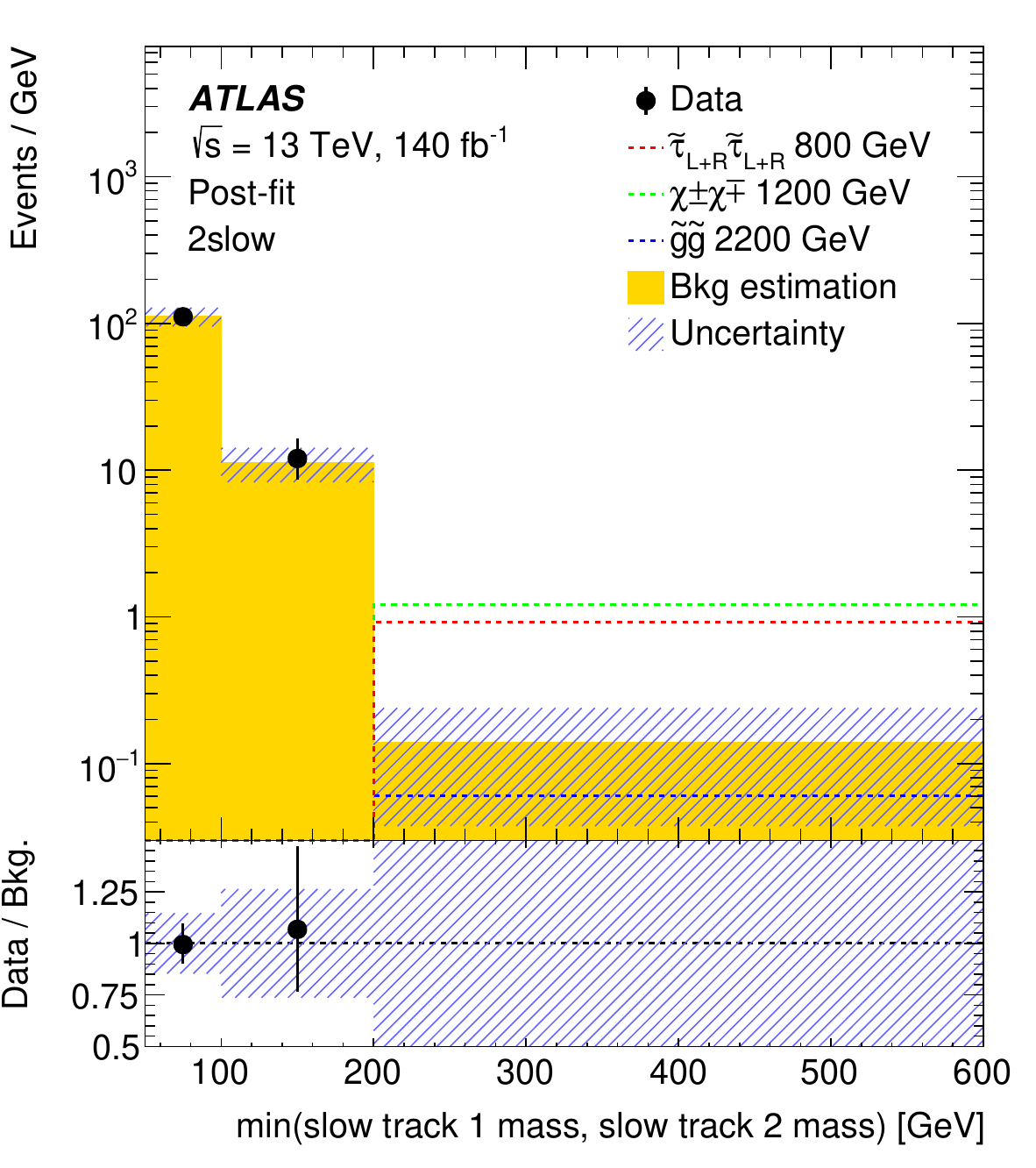} }\\
\subfloat[\label{fig:SRB_postFit}]{
\includegraphics[width=0.45\textwidth]{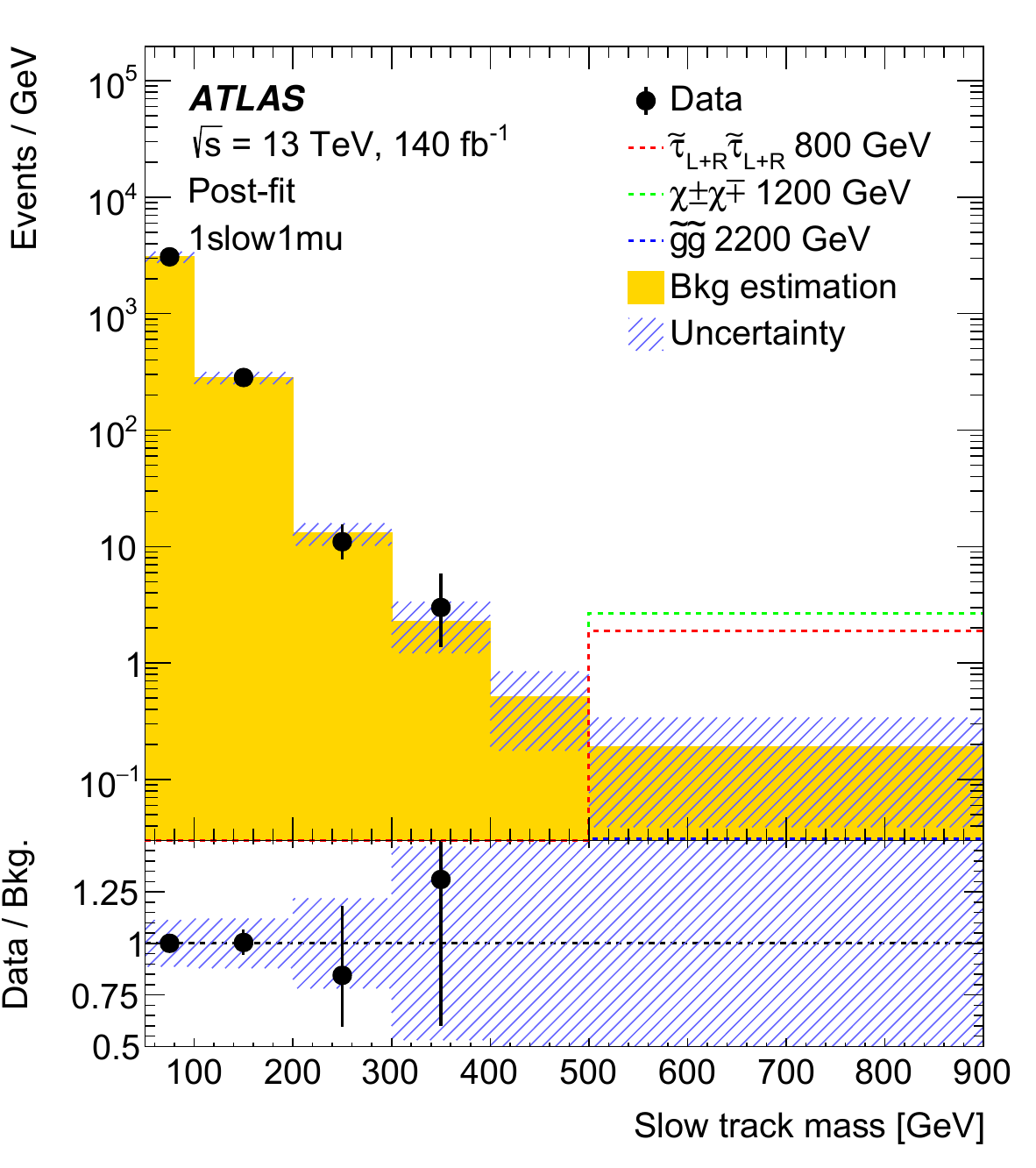}
\hspace{0.04\textwidth}}
\subfloat[\label{fig:SRC_postFit}]{
\includegraphics[width=0.45\textwidth]{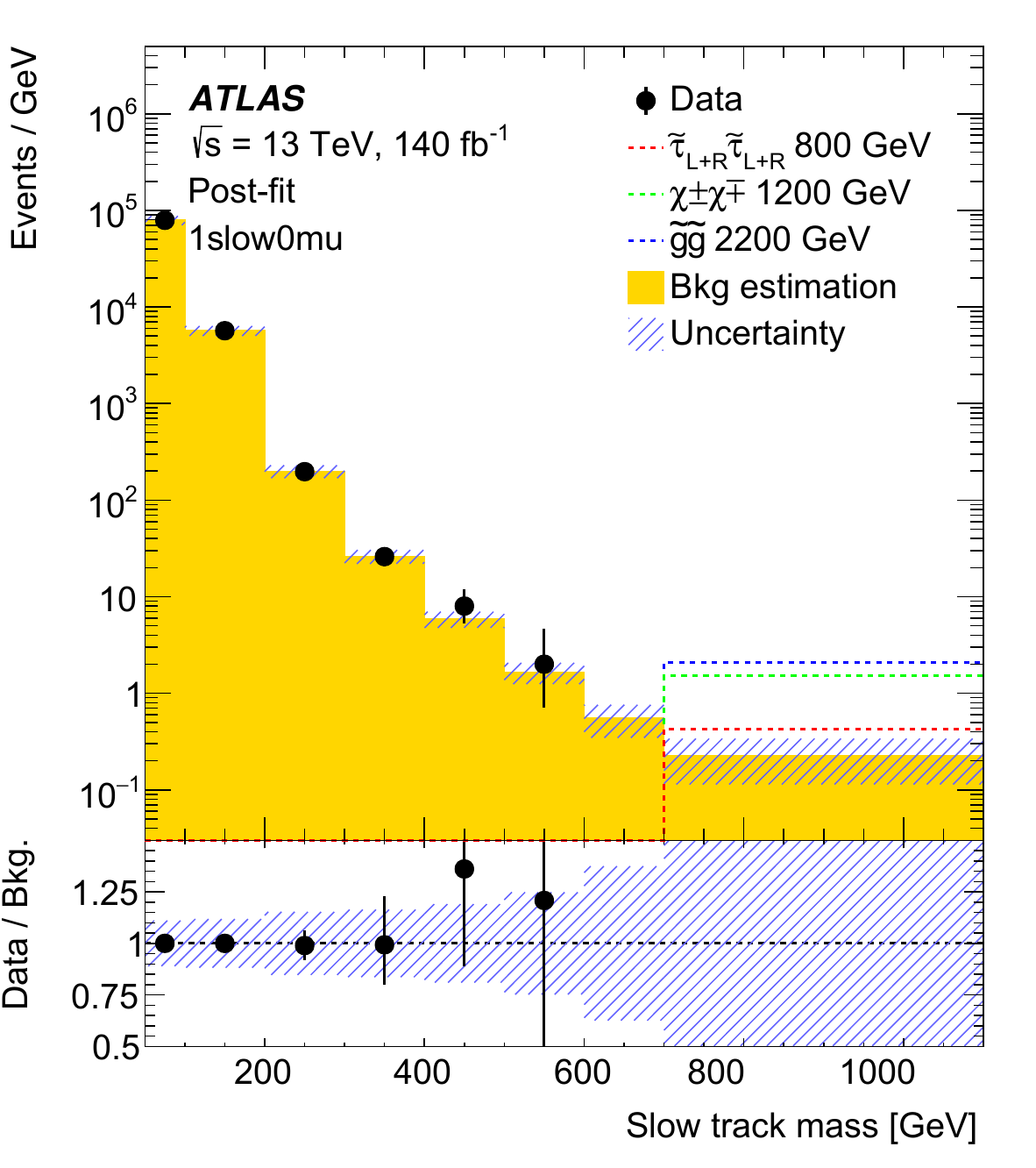}}
\caption{Measured data and expected background yields, obtained from the likelihood fit, in the three SRs and low-mass CR bins: \protect\subref{fig:SRA_postFit} \two, \protect\subref{fig:SRB_postFit} \oneone, and \protect\subref{fig:SRC_postFit} \onezero. For comparison, the predictions for an 800-\gev mass \stauLR, a 1.2-\tev chargino and a 2.1-\tev gluino signal are superimposed. Overflow entries are added to the rightmost bin. The lower panels show the ratio of the data to the background prediction.}
\label{fig:SRs}
\end{figure}

\Cref{fig:SRs} and \cref{tab:SRs} show the yields in the control and signal regions, covering the full mass distribution. No data events are observed in the highest-mass signal-enriched bins, still compatible with expected yields. In the lower-mass bins of the SRs and in the CRs, good agreement between the data and predicted background events is observed.

\FloatBarrier

\begin{table}[htbp]
\caption{Measured data event yields and expected background yields in the bins of the three SRs and the corresponding three low-mass CRs. }\label{tab:SRs}
\centering

\begin{tabular}{
l r@{,\,}l
>{\collectcell\num}r<{\endcollectcell}
@{\({}\pm{}\)}
>{\collectcell\num}l<{\endcollectcell}
r
}
\toprule
Regions &  \multicolumn{2}{c}{Mass bin [GeV]}  & \multicolumn{2}{c}{Background} & Observed data \\
\midrule
\CRtwo
& [50 & 100] & 112 & 16 & 111  \\
& [100 & 200] & 11.2 & 3.0 & 12 \\
\specialrule{0.001pt}{0.4ex}{0.65ex}
\SRtwo
& [200 & \(\infty\)] & 0.14 & 0.10 & 0  \\ \midrule
\CRoneone
& [50 & 100] & 3070 & 350 & 3075 \\
& [100 & 200] & 282 & 34 & 283 \\
& [200 & 300] & 13.0 & 2.9 & 11 \\
\specialrule{0.001pt}{0.4ex}{0.65ex}
\SRoneone
& [300 & 400] & 2.3 & 1.1 & 3 \\
& [400 & 500] & 0.51 & 0.34 & 0 \\
& [500 & \(\infty\)] & 0.19 & 0.15 & 0 \\ \midrule
\CRonezero
&  [50 & 100] & 79000 & 9000 & 78\,892 \\
& [100 & 200] & 5700 & 700 & 5676 \\
& [200 & 300] & 199 & 30 & 197 \\
& [300 & 400] & 26 & 4 & 26 \\
\specialrule{0.001pt}{0.4ex}{0.65ex}
\SRonezero
& [400 & 500] & 5.9 & 1.1 & 8 \\
& [500 & 600] & 1.7 & 0.4 & 2 \\
& [600 & 700] & 0.55 & 0.21 & 0 \\
& [700 & \(\infty\)] & 0.23 & 0.11 & 0 \\
\bottomrule
\end{tabular}

\end{table}

Since no significant excess over the background expectation is observed, model-dependent exclusion limits are extracted by performing a statistical interpretation of the SR results, using the \textsc{TRExFitter}~\cite{TRExFitter} framework. The procedure to extract the expected and observed limits uses model-dependent fits, and performs tests of the background-only and signal-plus-background hypotheses by using pseudo-experiments. Fits for both hypotheses are carried out simultaneously in all SRs and CRs and for each assumed benchmark point.
For the expected limits, an Asimov dataset is generated automatically from the background-only hypothesis.
The signal contribution to each region participating in the fit is taken into account together with its uncertainty according to the model predictions. Following the \cls prescription~\cite{Junk:1999kv,Read:2002hq}, the \(p\)-values of the signal-plus-background hypothesis are tested against those of the background-only hypothesis to extract the corresponding \cls values for each point. A signal point is considered excluded at 95\% confidence level (CL) when such values fall below a 5\% threshold.

\begin{figure}[htbp!]
\centering
\begin{subfigure}{.5\linewidth}
\includegraphics[width=\linewidth]{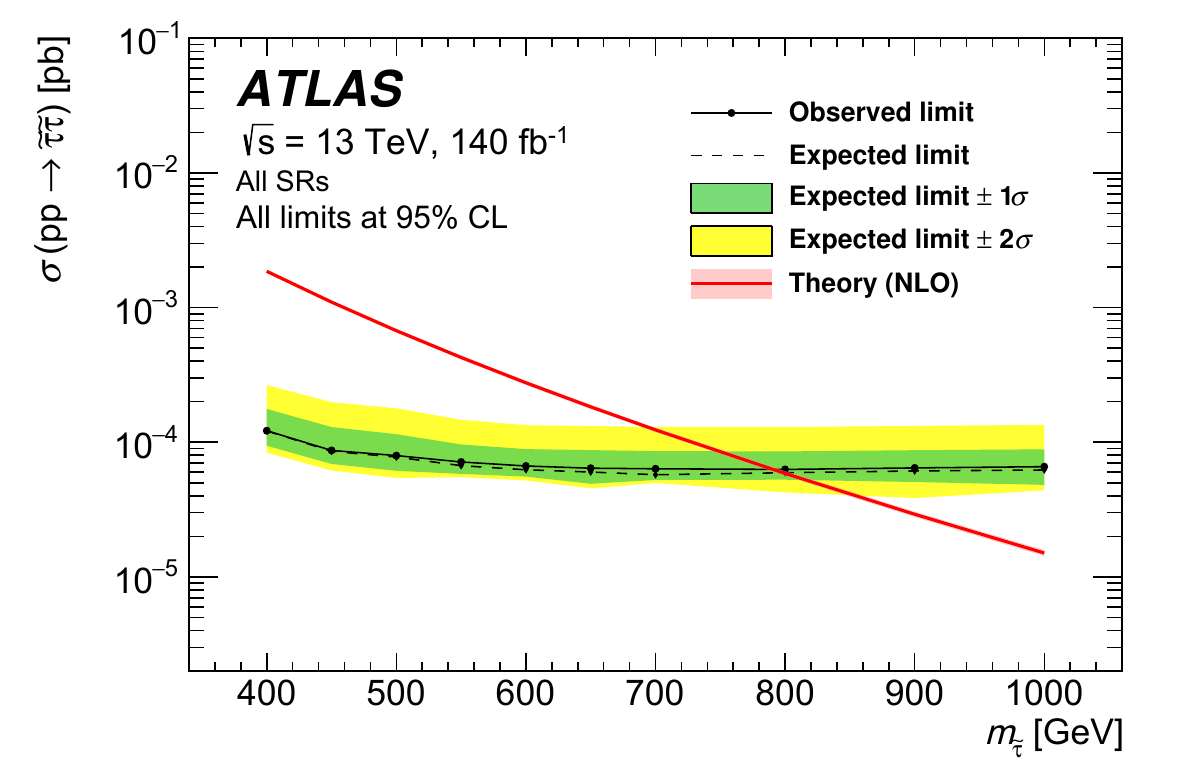}
\end{subfigure}\hfill
\caption{Observed (solid black line) and expected (dashed black line) cross-section upper limits combining the three SRs for \stauLR pair production. The shaded green (yellow) band represents the 1\(\sigma\) (2\(\sigma\)) confidence interval around the expected limit.
The theory prediction along with its 1\(\sigma\) uncertainty is shown as a red line and a light red band, respectively.}
\label{fig:brazilian_stau}
\end{figure}

\begin{figure}[htbp!]
\centering
\begin{subfigure}{.49\linewidth}
\includegraphics[width=\linewidth]{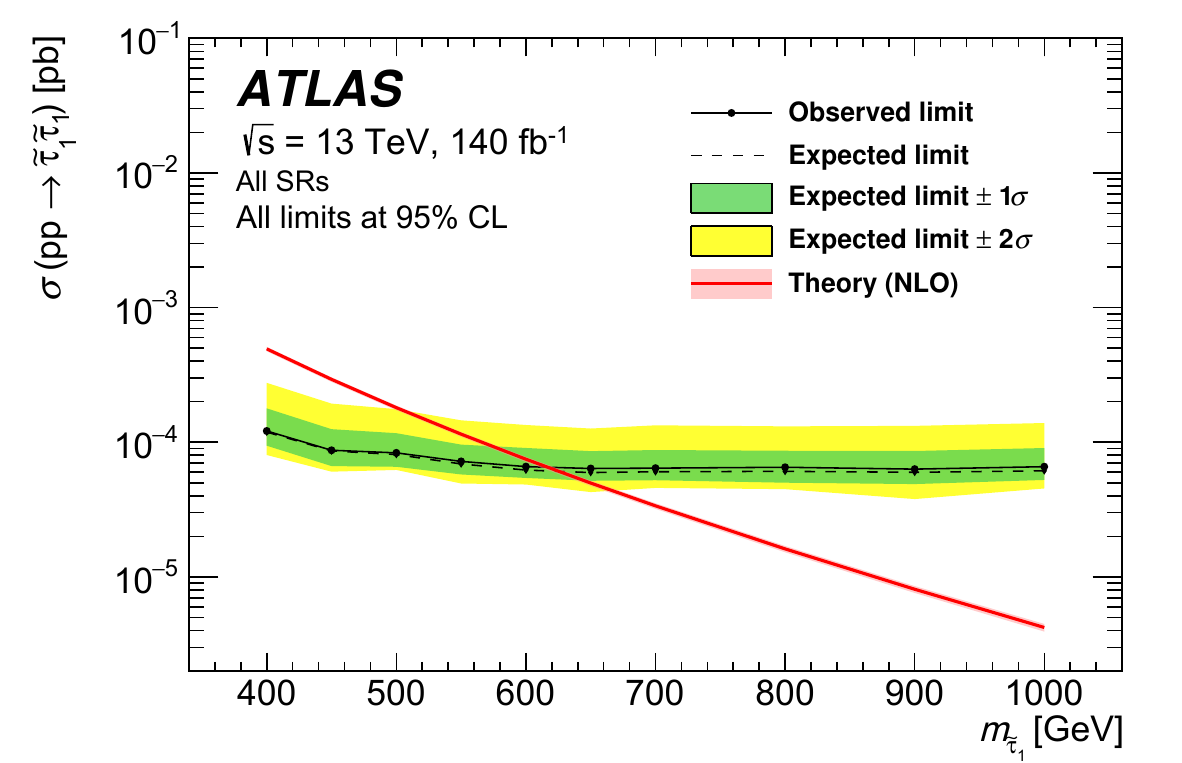}
\caption{}
\end{subfigure}\hfill
\begin{subfigure}{.49\linewidth}
\includegraphics[width=\linewidth]{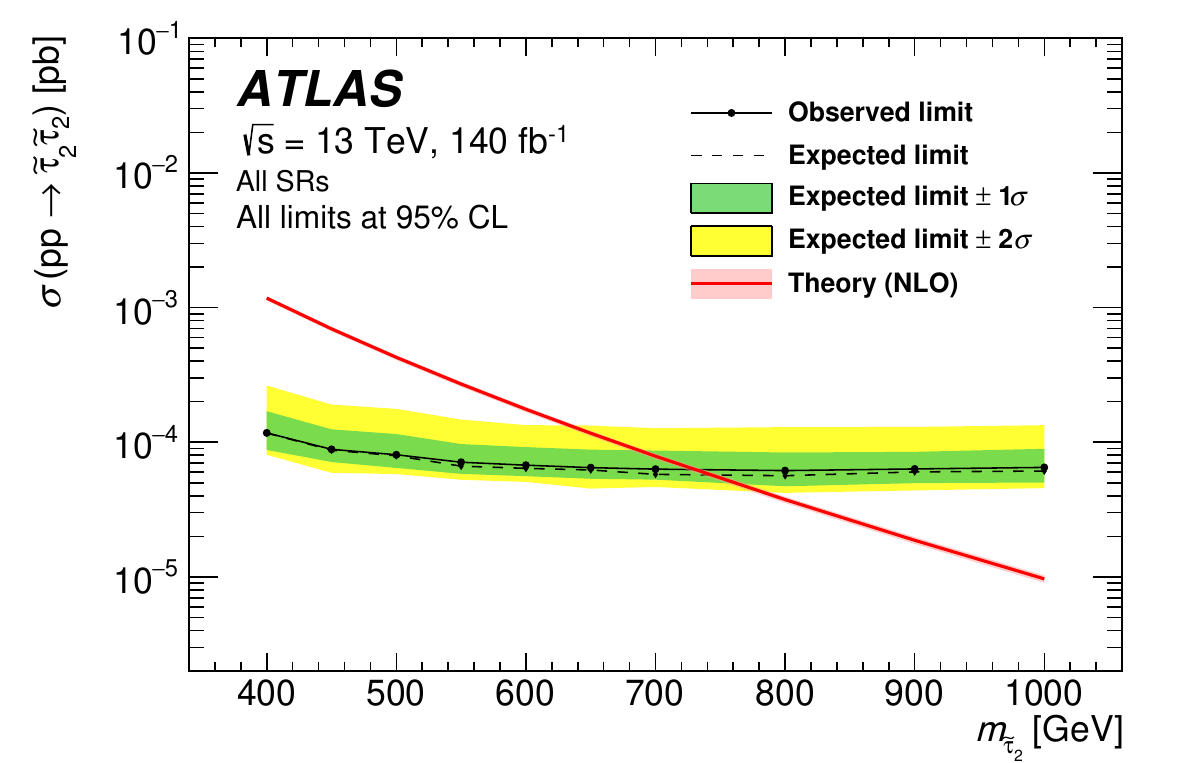}
\caption{}
\end{subfigure}
\caption{Observed (solid black line) and expected (dashed black line) cross-section upper limits combining the three SRs for (a) \stauone and (b) \stautwo pair production. The shaded green (yellow) band represents the 1\(\sigma\) (2\(\sigma\)) confidence interval around the expected limit. The theory prediction along with its 1\(\sigma\) uncertainty is shown as a red line and a light red band, respectively.}
\label{fig:brazilian_stauLR}
\end{figure}

\begin{figure}[htbp!]
\centering
\begin{subfigure}{.49\linewidth}
\includegraphics[width=\linewidth]{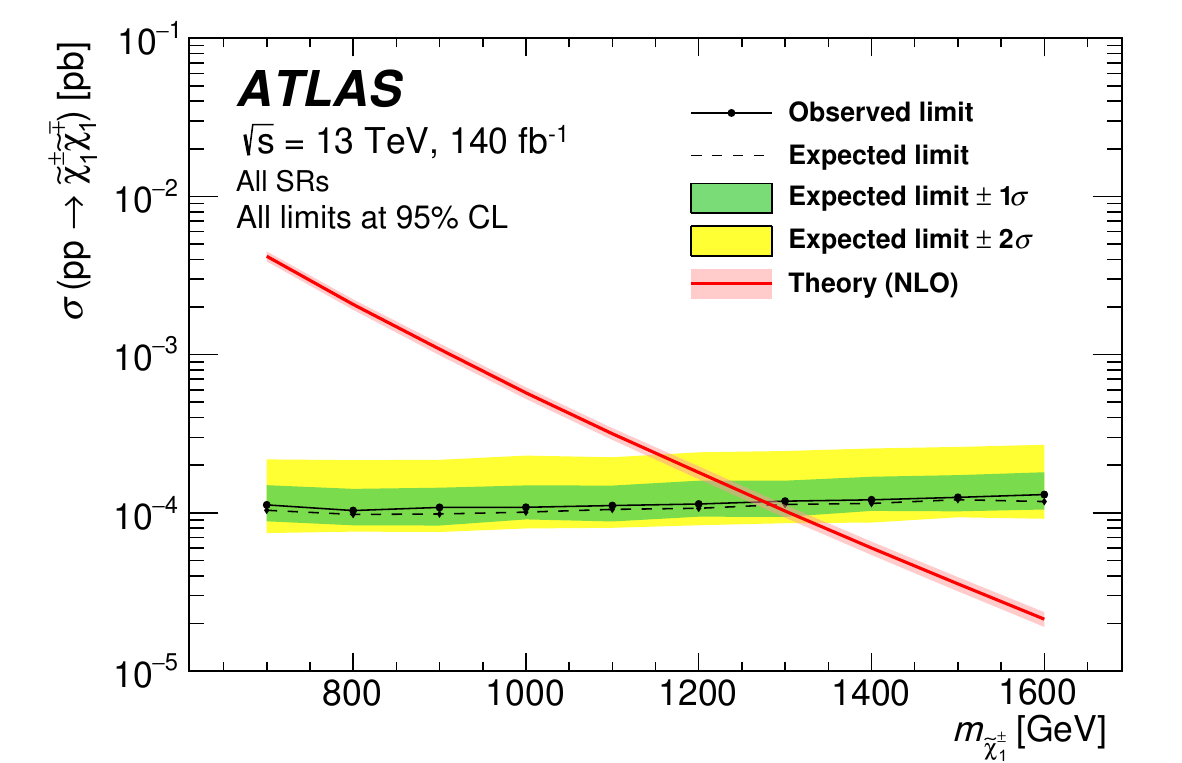}
\caption{}
\end{subfigure}\hfill
\begin{subfigure}{.49\linewidth}
\includegraphics[width=\linewidth]{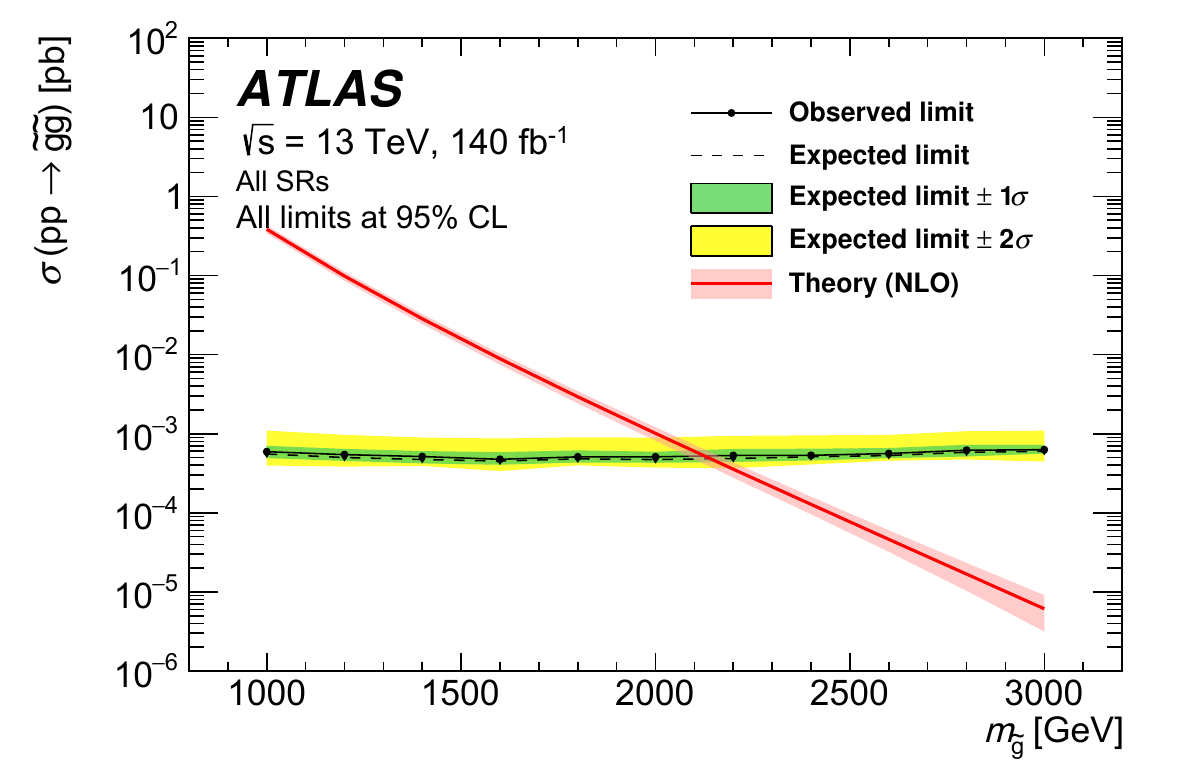}
\caption{}
\end{subfigure}
\caption{Observed (solid black line) and expected (dashed black line) cross-section upper limits combining the three SRs for (a) chargino and (b) gluino \Rhadron pair production. The shaded green (yellow) band represents the 1\(\sigma\) (2\(\sigma\)) confidence interval around the expected limit. The theory prediction along with its 1\(\sigma\) uncertainty is shown as a red line and a light red band, respectively.}
\label{fig:brazilian_chargino_rh}
\end{figure}

The expected and observed 95\% CL upper limits on the cross-sections for the five benchmark processes are shown in~\cref{fig:brazilian_stauLR,fig:brazilian_stau,fig:brazilian_chargino_rh} for production of chirally mixed \stau pairs, purely left- and right-handed \stau pairs, \chinoonepm pairs and \gluino \Rhadron pairs. All SRs are statistically combined.
The lower limits on the benchmarks' signal particle masses are extracted from the points of intersection between the cross-section upper limits and the predicted theoretical cross-sections, and are summarised in  \cref{tab:mass-limits}.

\begin{table}[htb!]
\centering
\caption{Comparison between the observed mass lower limits derived in this paper and the corresponding limits obtained in previous ATLAS and CMS analyses at \(\rts = 13~\tev\).}
\label{tab:mass-limits}
\begin{tabular}{lrrlrc}
\toprule
\multirow{2}{*}{Signal model} & Mass limit & Previous limit & \multirow{2}{*}{Previous analysis} & Int.\ lumi. & \multirow{2}{*}{Ref.} \\
& [GeV] & [GeV] & & [\ifb\!] & \\
\midrule
\stauLR\stauLR & 790 & 690 & CMS HSCP search & 101\phantom{.0} & \cite{CMS-EXO-18-002} \\
\stauone\stauone & 615 & 430 & Previous ATLAS SMP analysis  & 36.1 & \cite{SUSY-2016-32} \\
\stautwo\stautwo & 725 & -- & First interpretation & -- & -- \\
\chinoonepm\chinoonemp & 1230 & 1300 & ATLAS pixel \dedx + calo \(\beta\) & 140\phantom{.0} & \cite{HMBS-2024-68} \\
\gluino\gluino & 2100 & 2200 & ATLAS pixel \dedx + calo \(\beta\) & 140\phantom{.0} & \cite{HMBS-2024-68} \\
\bottomrule
\end{tabular}
\end{table}

For pair production of purely left- and right-handed \stau-sleptons, including \ppstauL and \ppstauR events, the observed (expected) mass lower limit of \(m_{\stauLR}>790~\gev\) (\(m_{\stauLR}>800~\gev\)) improves upon the recent CMS result of 690~\gev~\cite{CMS-EXO-18-002} and on the latest Run~2 ATLAS search using large specific ionisation in the pixel detector and \tof measurements in the hadronic calorimeter~\cite{HMBS-2024-68}, which set a limit of \(m_{\stauLR}>460~\gev\) at the longest lifetime. The observed (expected) mass lower limit for \stauone at 95\% CL is \(m_{\stauone}>615~\gev\) (\(m_{\stauone}>620~\gev\)), representing an improvement on the previous limit of 430~\gev obtained with 36.1~\ifb of ATLAS data~\cite{SUSY-2016-32}.
The observed (expected) limit for \stautwo is \(m_{\stautwo}>725~\gev\) (\(m_{\stautwo}>730~\gev\)), marking the first interpretation for \stautwo pair production.

The observed (expected) 95\% CL lower limit on \chinoonepm masses is 1230~\gev (1280~\gev), which is comparable to, but slightly weaker than, the limit of 1300~\gev reported in the full-Run-2 pixel \dedx search~\cite{HMBS-2024-68}.
In the case of \gluino \Rhadron production, the observed (expected) 95\% CL exclusion of gluinos with masses up to 2.1~\tev (2.13~\tev) is comparable to the limits of 2.2~\tev derived in Ref.~\cite{HMBS-2024-68}.

The sensitivity to gluino \Rhadrons is relatively low compared to the other signals, as \Rhadrons can be produced in charged or neutral states from gluino hadronisation.
Stochastic hadronic interactions with the detector material may induce charge transitions, resulting in \Rhadrons reaching the MS as neutral, charged, or doubly charged particles. This feature results in the one-track SR, \SRonezero, providing the best sensitivity to \Rhadrons, whereas the constraints on charginos and \stau-sleptons are led by the \SRtwo and \SRoneone regions.


%
%
\FloatBarrier

%
\section{Conclusion}
\label{sec:conclusion}

A search for charged long-lived massive particles is performed using \(\sqs = 13~\tev\) proton--proton collision data collected by the ATLAS detector at the LHC between 2015 and 2018, corresponding to an integrated luminosity of \(\lumi\).
The identification of these particles is based on candidates with velocity  significantly lower than the speed of light, measured in the resistive-plate chambers of the muon spectrometer, profiting from their excellent timing resolution, which leads to a considerable increase in sensitivity compared to the previous ATLAS search.

No significant excess over the expected background is observed. Upper limits at 95\% CL are placed on the production cross-sections of long-lived \(\stau\)-sleptons, charginos and \Rhadrons, leading to lower limits on their masses.
The pair production of stable \stauone and \stautwo is excluded for masses below 615 and 725~\gev, respectively, while stable \stauLR pair production is excluded for \stauLR masses below 790~\gev.
Pair production of stable charginos is excluded for \chinoonepm masses below 1230~\gev, while pair production of gluinos that form \Rhadrons is excluded for \gluino masses below 2.1~\tev.

The chargino and \Rhadron constraints provide an independent confirmation of previous results obtained with different detector technologies and observables. The sensitivity to \stau-sleptons is significantly better than in previous searches for \stauone and \stauLR, improving the mass bounds by 185~\gev and 100~\gev, respectively. This analysis presents the first interpretation for \stautwo pair production. The results are complementary to those of searches for SUSY particles which decay either promptly or within the ATLAS detector volume.


%
%
%
%
%
\section*{Acknowledgements}
%

%

%
%

%
%

We thank CERN for the very successful operation of the LHC and its injectors, as well as the support staff at
CERN and at our institutions worldwide without whom ATLAS could not be operated efficiently.

The crucial computing support from all WLCG partners is acknowledged gratefully, in particular from CERN, the ATLAS Tier-1 facilities at TRIUMF/SFU (Canada), NDGF (Denmark, Norway, Sweden), CC-IN2P3 (France), KIT/GridKA (Germany), INFN-CNAF (Italy), NL-T1 (Netherlands), PIC (Spain), RAL (UK) and BNL (USA), the Tier-2 facilities worldwide and large non-WLCG resource providers. Major contributors of computing resources are listed in Ref.~\cite{ATL-SOFT-PUB-2026-001}.

We gratefully acknowledge the support of ANPCyT, Argentina; YerPhI, Armenia; ARC, Australia; BMWFW and FWF, Austria; ANAS, Azerbaijan; CNPq and FAPESP, Brazil; NSERC, NRC and CFI, Canada; CERN; ANID, Chile; CAS, MOST, NSFC and FRFCU, China; Minciencias, Colombia; MEYS CR, Czech Republic; DNRF and DNSRC, Denmark; IN2P3-CNRS and CEA-DRF/IRFU, France; SRNSFG, Georgia; BMFTR, HGF and MPG, Germany; GSRI, Greece; RGC and Hong Kong SAR, China; ICHEP and Academy of Sciences and Humanities, Israel; INFN, Italy; MEXT and JSPS, Japan; CNRST, Morocco; NWO, Netherlands; RCN, Norway; MNiSW, Poland; FCT, Portugal; MNE/IFA, Romania; MSTDI, Serbia; MSSR, Slovakia; ARIS and MVZI, Slovenia; DSI/NRF, South Africa; MICIU/AEI, Spain; SRC and Wallenberg Foundation, Sweden; SERI, SNSF and Cantons of Bern and Geneva, Switzerland; NSTC, Taipei; TENMAK, T\"urkiye; STFC/UKRI, United Kingdom; DOE and NSF, United States of America.

Individual groups and members have received support from BCKDF, CANARIE, CRC and DRAC, Canada; CERN-CZ and PRIMUS, Czech Republic; COST, ERC, ERDF, Horizon 2020 and Marie Sk{\l}odowska-Curie Actions, European Union; Investissements d'Avenir Labex, Investissements d'Avenir Idex and ANR, France; DFG and AvH Foundation, Germany; Herakleitos, Thales and Aristeia programmes co-financed by EU-ESF and the Greek NSRF, Greece; BSF-NSF and MINERVA, Israel; NCN and NAWA, Poland; La Caixa Banking Foundation, CERCA and AGAUR programs from Generalitat de Catalunya and PROMETEO and GenT Programmes Generalitat Valenciana, Spain; G\"{o}ran Gustafssons Stiftelse, Sweden; The Royal Society and Leverhulme Trust, United Kingdom; Eric and Wendy Schmidt Fund for Strategic Innovation, United States of America.

In addition, individual members wish to acknowledge support from Chile: Agencia Nacional de Investigaci\'on y Desarrollo (FONDECYT 1230812, FONDECYT 1230987, FONDECYT 1240721, FONDECYT 1240864, FONDECYT 3240661); China: Fundamental Research Funds for the Central Universities (010-63263105), Chinese Ministry of Science and Technology (MOST-2023YFA1605700), National Natural Science Foundation of China (NSFC-W2543003, NSFC-W2543005); Czech Republic: Czech Science Foundation (GACR - 24-11373S), Ministry of Education Youth and Sports (ERC-CZ-LL2327, FORTE CZ.02.01.01/00/22\_008/0004632); EU: H2020 European Research Council (ERC - 101002463); European Union: European Research Council (BARD No. 101116429, ERC - 101219398, ERC 101089007), European Regional Development Fund (HE COFUND GA No.101081355, ERDF), Marie Sklodowska-Curie Actions (GAP-101168829); France: Agence Nationale de la Recherche (ANR-22-EDIR-0002, ANR-24-CE31-0504-01); Germany: Deutsche Forschungsgemeinschaft (DFG - 469666862); China: Research Grants Council (GRF); Italy: Istituto Nazionale di Fisica Nucleare (LHC-MIUR - 28003/2025), Ministero dell'Università e della Ricerca (NextGenEU I53D23000820006 M4C2.1.1, SOE2024\_0000023); Japan: Japan Society for the Promotion of Science (JSPS KAKENHI  JP25H0063, JSPS KAKENHI JP22H04944, JSPS KAKENHI JP24K23939, JSPS KAKENHI JP24KK0251, JSPS KAKENHI JP25H00650, JSPS KAKENHI JP25H01291, JSPS KAKENHI JP25K01011, JSPS KAKENHI JP25K01023, JSPS KAKENHI JP25KK0047); Poland: Polish National Science Centre (NCN OPUS 2023/51/B/ST2/02507, NCN OPUS nr 2022/47/B/ST2/03059, UMO-2019/34/E/ST2/00393, UMO-2021/42/E/ST2/00350, UMO-2022/47/O/ST2/00148, UMO-2023/49/B/ST2/04085, UMO-2023/51/B/ST2/00920, UMO-2024/53/N/ST2/00869); Spain: Agència de Gestió d'Ajuts Universitaris i de Recerca. (AGAUR - 2023 BP 00141), Ministry of Science and Innovation (RYC2019-028510-I, RYC2020-030254-I, RYC2021-031273-I, RYC2022-038164-I), Ministerio de Ciencia, Innovación y Universidades/Agencia Estatal de Investigaci\'on (EU NextGenerationEU (PRTR-C17.I1), PID2022-142604OB-C22); Sweden: Carl Trygger Foundation (CTS 22:2312), Swedish Research Council (VR 2021-03651, VR 2022-03845, VR 2022-04683, VR 2023-03403, VR 2023-04654, VR 2024-05311, VR 2024-05451, VR 2025-05940), Knut and Alice Wallenberg Foundation (KAW 2023.0366); United Kingdom: The Binks Trust, Royal Society (NIF-R1-231091); United States of America: U.S. Department of Energy (ECA DE-AC02-76SF00515), John Templeton Foundation (John Templeton Foundation 63206), Neubauer Family Foundation.

%
%


%
\clearpage
\printbibliography
\clearpage
 
\begin{flushleft}
\hypersetup{urlcolor=black}
{\Large The ATLAS Collaboration}

\bigskip

\AtlasOrcid[0000-0002-6665-4934]{G.~Aad}$^\textrm{\scriptsize 102}$,
\AtlasOrcid[0000-0001-7616-1554]{E.~Aakvaag}$^\textrm{\scriptsize 17}$,
\AtlasOrcid[0000-0002-5888-2734]{B.~Abbott}$^\textrm{\scriptsize 121}$,
\AtlasOrcid[0000-0002-0287-5869]{S.~Abdelhameed}$^\textrm{\scriptsize 83b}$,
\AtlasOrcid[0000-0002-1002-1652]{K.~Abeling}$^\textrm{\scriptsize 54}$,
\AtlasOrcid[0000-0001-5763-2760]{N.J.~Abicht}$^\textrm{\scriptsize 48}$,
\AtlasOrcid[0000-0002-8496-9294]{S.H.~Abidi}$^\textrm{\scriptsize 30}$,
\AtlasOrcid[0009-0003-6578-220X]{M.~Aboelela}$^\textrm{\scriptsize 44}$,
\AtlasOrcid[0000-0002-9987-2292]{A.~Aboulhorma}$^\textrm{\scriptsize 36e}$,
\AtlasOrcid[0000-0001-5329-6640]{H.~Abramowicz}$^\textrm{\scriptsize 154}$
% ...
\bigskip
\\

% ...
$^{17}$Department for Physics and Technology, University of Bergen, Bergen; Norway.\\
% ...
$^{30}$Physics Department, Brookhaven National Laboratory, Upton NY; United States of America.\\
% ...
$^{36}$$^{(a)}$Facult\'e des Sciences Ain Chock, Universit\'e Hassan II de Casablanca;$^{(b)}$Facult\'{e} des Sciences, Universit\'{e} Ibn-Tofail, K\'{e}nitra;$^{(c)}$Facult\'e des Sciences Semlalia, Universit\'e Cadi Ayyad, LPHEA-Marrakech;$^{(d)}$LPMR, Facult\'e des Sciences, Universit\'e Mohamed Premier, Oujda;$^{(e)}$Facult\'e des sciences, Universit\'e Mohammed V, Rabat;$^{(f)}$Institute of Applied Physics, Mohammed VI Polytechnic University, Ben Guerir; Morocco.\\
% ...
$^{44}$Physics Department, Southern Methodist University, Dallas TX; United States of America.\\
% ...
$^{48}$Fakult\"{a}t Physik, Technische Universit{\"a}t Dortmund, Dortmund; Germany.\\
% ...
$^{54}$II. Physikalisches Institut, Georg-August-Universit\"{a}t G\"ottingen, G\"ottingen; Germany.\\
% ...
$^{83}$$^{(a)}$Khalifa University of Science and Technology, Abu Dhabi;$^{(b)}$New York University Abu Dhabi, Abu Dhabi;$^{(c)}$United Arab Emirates University, Al Ain;$^{(d)}$University of Sharjah, Sharjah; United Arab Emirates.\\
% ...
$^{102}$CPPM, Aix-Marseille Universit\'e, CNRS/IN2P3, Marseille; France.\\
% ...
$^{121}$Homer L. Dodge Department of Physics and Astronomy, University of Oklahoma, Norman OK; United States of America.\\
% ...
$^{154}$Raymond and Beverly Sackler School of Physics and Astronomy, Tel Aviv University, Tel Aviv; Israel.\\
% ...
$^{a}$ Also at Affiliated with an institute formerly covered by a cooperation agreement with CERN.\\
$^{b}$ Also at An-Najah National University, Nablus; Palestine.\\
$^{c}$ Also at Borough of Manhattan Community College, City University of New York, New York NY; United States of America.\\
$^{d}$ Also at Center for Interdisciplinary Research and Innovation (CIRI-AUTH), Thessaloniki; Greece.\\
$^{e}$ Also at Centre of Physics of the Universities of Minho and Porto (CF-UM-UP); Portugal.\\
$^{f}$ Also at CERN, Geneva; Switzerland.\\
% ...

\end{flushleft}


%

%
%

%

%
%
%
%

\end{document}